\documentclass[ reprint, amsmath,amssymb, aps,pra,superscriptaddress]
{revtex4-2}
\usepackage{tikz}
\usetikzlibrary{arrows.meta}
\usepackage{amscd}
\usepackage{amsthm}
\usepackage{graphicx}
\usepackage{mathdots}
\usepackage{epstopdf}
\usepackage{enumerate}
\usepackage{changepage}
\usepackage{amsmath}
\usepackage{booktabs}
\usepackage{tabularx}
\usepackage{float}
\usepackage{bbm}
\usepackage{bm}
\usepackage{braket}
\usepackage[
colorlinks,
linkcolor = blue,
citecolor = blue,
urlcolor = blue]{hyperref}
\def \qed {\hfill \vrule height7pt width 7pt depth 0pt}
\newtheorem{theorem}{Theorem}

\newtheorem{lemma}{Lemma}
\newtheorem{proposition}{Proposition}

\usepackage{dcolumn}
\usepackage{bm}
\usepackage{bbm}

\newcommand{\Tr}{\operatorname{Tr}}
\newcommand{\D}{\mathcal{D}}

\begin{document}

\title{Complementarity relations and nonlocal advantages of Kirkwood-Dirac nonclassicality in high-dimensional systems}

\author{Ying-Hui Yang}
\email{yangyinghui4149@163.com}
\affiliation{School of Mathematics and Information Science,
Henan Polytechnic University, Jiaozuo 454000, China}

\author{Bo-Han Xue}
\email{bohan\_xue@163.com}
\affiliation{School of Mathematics and Information Science,
Henan Polytechnic University, Jiaozuo 454000, China}

\author{Xiao-Li Wang}
\email{abwxl@126.com}
\affiliation{School of Mathematics and Information Science,
Henan Polytechnic University, Jiaozuo 454000, China}

\author{Ming-Liang Hu}
\email{Corresponding author: mingliang0301@163.com}
\affiliation{School of Science, Xi’an University of Posts and Telecommunications, Xi’an 710121, China}

\author{Shao-Ming Fei}
\email{feishm@cnu.edu.cn}
\affiliation{School of Mathematical Sciences,
Capital Normal University, Beijing 100048, China}

\begin{abstract}
The Kirkwood-Dirac (KD) nonclassicality of quantum states serves as a valuable resource in quantum information processing. We first establish a state-dependent complementarity bound for the $\ell_1$-norm measure of KD nonclassicality in terms of the $\ell_1$-norm of quantum coherence, valid for arbitrary states and any set of mutually unbiased bases (MUBs) in any dimension. Then two state-independent complementarity relations for the \(\ell_1\)-norm and trace-norm measures of KD nonclassicality are established for any complete set of MUBs in prime-power dimensions. For any bipartite state $\rho^{AB}$ with the subsystem $B$ of prime-power dimension, we study the average KD nonclassicality of the conditional state ensembles on $B$ induced by local measurements on $A$, by introducing associated functionals to characterize the nonlocal advantages of KD nonclassicality (NAKDNC). We show that if a $\rho^{AB}$ has NAKDNC, then it is necessarily steerable from $A$ to $B$.
\end{abstract}

\maketitle

\section{Introduction}

The quasiprobability distributions provide a useful framework for characterizing the quantumnesses of quantum states and analyzing the nonclassical features of quantum theory~\cite{arvidsson2024properties}. As an important quasiprobability distribution, the Kirkwood-Dirac (KD) distribution \cite{kirkwood1933,dirac1945} is defined with respect to (w.r.t.) a pair of measurement bases and takes even negative or nonreal values. A state is said to be KD
classical (also KD positive) w.r.t. a pair of measurement bases if all entries of its KD distribution are nonnegative real numbers. Otherwise, it is KD nonclassical~\cite{de2021complete,arvidsson2024properties,arvidsson2021conditions,yang2023uncertainty}. KD nonclassicality is closely related to fundamental quantum
features, including noncommutativity, measurement incompatibility,
uncertainty~\cite{arvidsson2021conditions,de2021complete,de2023relating,
budiyono2024sufficient,lostaglio2023kirkwood} and quantum coherence~\cite{budiyono2023quantifying,budiyono2024quantum}. Beyond these foundational connections, the KD distribution is
closely related to weak values~\cite{dressel2015weak,wagner2024quantum} and has found applications in
quantum metrology~\cite{arvidsson2020quantum,lupu2022negative},
direct measurements of quantum states~\cite{lundeen2012procedure,bamber2014observing,thekkadath2016direct},
quantum thermodynamics~\cite{lostaglio2018quantum,levy2020quasiprobability,
gherardini2024quasiprobabilities}, and the characterization of information
scrambling in many-body quantum systems~\cite{yunger2018quasiprobability,gonzalez2019out}. KD nonclassicality is also a necessary resource for quantum computing~\cite{thio2026necessary}.
Owing to the importance of KD nonclassicality, the geometric structure of KD classical states~\cite{arvidsson2024properties,de2021complete,
langrenez2024characterizing,yang2024geometry,
xu2024kirkwood,langrenez2026minimality,cai2026directedgraph,de2025kirkwood}
and the measures of KD nonclassicality~\cite{arvidsson2024properties,arvidsson2021conditions,
gonzalez2019out,he2024nonclassicality,zheng2026}
have been extensively investigated.

The complementarity relations play a fundamental role in quantum theory,
rooted in the Bohr's principle of complementarity~\cite{bohr1928}.
Wootters and Zurek provided a quantitative formulation of this
principle for the double-slit experiment~\cite{wootters1979},
while Englert derived an inequality satisfied by the fringe visibility
and distinguishability of the ways~\cite{englert1996}.
In quantum information theory, complementarity relations have also been investigated for basis-dependent quantum quantities. For quantum coherence, Cheng and Hall established complementarity
relations for the $\ell_1$-norm and relative entropy measures w.r.t.
mutually unbiased bases (MUBs)~\cite{cheng2015}.
Analogous complementarity relations were subsequently derived for
quantum imaginarity in qubit systems~\cite{wei2024imaginarity}.
Recently, Hu \textit{et al.} established a complementarity relation
for the $\ell_1$-norm measure of KD nonclassicality in qubit systems~\cite{hu2025}, while Zheng \textit{et al.} derived complementarity relations
for the trace-norm measure of KD nonclassicality in qubit and qutrit
systems~\cite{zheng2026}, for which ($2\leq d\leq 5$) complete sets of MUBs are unique up to equivalence~\cite{brierley2010mubs}.

Complementarity relations can be used to investigate quantum correlations in bipartite systems.
Mondal \textit{et al.}~\cite{mondal2017} demonstrated the nonlocal advantage of quantum coherence based on complementarity relations of quantum coherence in two-qubit systems.
Hu and Fan~\cite{hu2018} then generalized this result to $\mathbb{C}^{p^{r}}\otimes \mathbb{C}^{p^{r}}$, where $p$ is prime.
Ghosh \textit{et al.}~\cite{ghosh2023} developed a generalized criterion for the nonlocal advantage of quantum coherence.
A similar approach was introduced for quantum imaginarity, yielding the nonlocal advantage of quantum imaginarity from complementarity relations of quantum imaginarity~\cite{wei2024imaginarity}.
Recently, Hu \textit{et al.}~\cite{hu2025} and Zheng \textit{et al.}~\cite{zheng2026}
demonstrated the nonlocal advantage of KD nonclassicality (NAKDNC) based on different complementarity relations:
the complementarity relation associated with the $\ell_1$-norm measure of KD nonclassicality in qubit systems, and the complementarity relation associated with the trace-norm measure of KD nonclassicality in qubit and qutrit systems.

A natural question is whether the complementarity relations for KD nonclassicality and the associated NAKDNC can be generalized to higher-dimensional systems.
In this paper, we first obtain a state-dependent complementarity bound for the $\ell_1$-norm measure of KD nonclassicality in terms of the $\ell_1$-norm of quantum coherence, which holds for arbitrary states and any set of MUBs in any dimension. For pure states, a tighter bound is further derived. 
Second, for prime-power dimensional systems, we establish two state-independent complementarity relations for the $\ell_1$-norm and trace-norm measures of KD nonclassicality. These two bounds depend only on the system dimension rather than the quantum states.
Although the equivalence relations among different
complete sets of MUBs in prime-power dimensions
$d>5$ are not yet fully understood, the
complementarity relations established here
hold for any complete set of MUBs.
Using the above complementarity relations
with bounds depending only on the system dimension, we introduce two NAKDNC
functionals and derive the corresponding criteria.
We show that the corresponding NAKDNC functionals
are invariant under local unitary transformations. 
Furthermore, a bipartite state exhibiting
NAKDNC is steerable.
To illustrate these results, we consider two-qudit
isotropic states.
For odd prime dimensions, we derive an exact analytical expression
for the NAKDNC functional associated with the trace-norm
measure of KD nonclassicality.

The remainder of the paper is organized as follows.
In Sec.~\ref{sec:preliminaries}, we review the KD distribution and introduce the two measures of KD nonclassicality considered in this work.
In Sec.~\ref{sec:complementarity}, we establish complementarity relations for these measures w.r.t. a set of MUBs. In Sec.~\ref{sec:KD nonlocal advantage}, we characterize NAKDNC
for high-dimensional bipartite states, establish its connection with quantum steering, and illustrate these results using isotropic states.
Finally, Sec.~\ref{sec:conclusion} summarizes our results.

\section{Preliminaries}
\label{sec:preliminaries}

Let $\mathcal{H}_B$ be a $d$-dimensional complex Hilbert space.
Let $B_j=\{\ket{b_m^{(j)}}\}_{m=1}^{d}$ and $B_k=\{\ket{b_n^{(k)}}\}_{n=1}^{d}$ be two orthonormal bases of $\mathcal{H}_B$, with $P_m^{(j)}=\ket{b_m^{(j)}}\bra{b_m^{(j)}}$ and
$P_n^{(k)}=\ket{b_n^{(k)}}\bra{b_n^{(k)}}$ the corresponding rank-one projectors on bases $B_j$ and $B_k$, respectively. Denote $\D(\mathcal{H}_B)$ the set of density operators on $\mathcal{H}_B$. 

For a quantum state $\rho\in\D(\mathcal{H}_B)$, the KD distribution w.r.t. a pair of bases
$(B_j,B_k)$ is defined as the $d\times d$ matrix with entries
\begin{equation}
q_{mn}^{B_j,B_k}(\rho)
=\Tr(P_n^{(k)}P_m^{(j)}\rho)
=\langle b_n^{(k)}|b_m^{(j)}\rangle
\langle b_m^{(j)}|\rho|b_n^{(k)}\rangle.
\label{eq:kd}
\end{equation}
The KD distribution is a quasiprobability distribution, which satisfies
$\sum_{m,n}q_{mn}^{B_j,B_k}(\rho)=1$, $\sum_{m}q_{mn}^{B_j,B_k}(\rho)=\bra{b_n^{(k)}}\rho\ket{b_n^{(k)}}$ and $\sum_{n}q_{mn}^{B_j,B_k}(\rho)=\bra{b_m^{(j)}}\rho\ket{b_m^{(j)}}$. However, it allows some entries to take negative or nonreal values. A quantum state $\rho$ is said to be KD classical w.r.t. $(B_j,B_k)$ if
$q_{mn}^{B_j,B_k}(\rho)\geq 0$ for all $m,n$. Otherwise, it is said to be KD
nonclassical. All KD classical states w.r.t. $(B_j,B_k)$ constitute a convex set denoted by $\mathcal{C}_{B_j,B_k}$.

Consider two measures of KD nonclassicality.
The first one is the $\ell_1$-norm measure of KD nonclassicality~\cite{arvidsson2021conditions,hu2025}:
\begin{equation}
M_{\ell_1}^{B_j,B_k}(\rho)
=
\sum_{m,n=1}^{d}
\lvert q_{mn}^{B_j,B_k}(\rho)\rvert-1.
\label{eq:ml1}
\end{equation}
It satisfies $M_{\ell_1}^{B_j,B_k}(\rho)\geq 0$, and
$M_{\ell_1}^{B_j,B_k}(\rho)=0$ if and only if $\rho$ is KD classical
w.r.t. $(B_j,B_k)$, i.e., $\rho\in\mathcal{C}_{B_j,B_k}$.

The second one is the trace-norm measure of KD nonclassicality~\cite{zheng2026}:
\begin{equation}
M_{\mathrm{tr}}^{B_j,B_k}(\rho)
=
\min_{\sigma\in\mathcal{C}_{B_j,B_k}}
\|\rho-\sigma\|_1,
\label{eq:mtr}
\end{equation}
where $\|X\|_1=\Tr\sqrt{X^\dagger X}$. It
satisfies $M_{\mathrm{tr}}^{B_j,B_k}(\rho)\geq 0$, and
$M_{\mathrm{tr}}^{B_j,B_k}(\rho)=0$ if and only if
$\rho\in\mathcal{C}_{B_j,B_k}$.

Although the KD distribution generally depends on the order of the two bases $B_j$ and $B_k$, the values of the two measures defined above remain unchanged when the order of the two bases is swapped. This property is stated in the following lemma. 

\begin{lemma}
\label{lem:basis_exchange}
Given a pair of bases $B_j$ and $B_k$, for any state $\rho\in\mathcal D(\mathcal H_B)$, the following equation holds:
\begin{equation}
M_{\gamma}^{B_j,B_k}(\rho)
=
M_{\gamma}^{B_k,B_j}(\rho),
\qquad
\gamma\in\{\ell_1,\mathrm{tr}\}.
\label{eq:exchange}
\end{equation}
\end{lemma}

\begin{proof}
Since $\rho$, $P_m^{(j)}$ and $P_n^{(k)}$ are Hermitian,
it follows that
\begin{align}
q_{nm}^{B_k,B_j}(\rho)
&=\Tr(P_m^{(j)}P_n^{(k)}\rho)
\notag\\
&=\bigl[\Tr(P_n^{(k)}P_m^{(j)}\rho)\bigr]^*
=\bigl[q_{mn}^{B_j,B_k}(\rho)\bigr]^*,
\label{eq:exchangeKD}
\end{align}
where the superscript $^*$ denotes the complex conjugation. 

For the $\ell_1$-norm measure, using
Eq.~\eqref{eq:exchangeKD}, we obtain
\begin{align*}
M_{\ell_1}^{B_k,B_j}(\rho)
&=\sum_{n,m=1}^{d}
\lvert q_{nm}^{B_k,B_j}(\rho)\rvert-1\\
&=\sum_{m,n=1}^{d}
\lvert q_{mn}^{B_j,B_k}(\rho)\rvert-1
=M_{\ell_1}^{B_j,B_k}(\rho).
\end{align*}

For the trace-norm measure, let $\sigma\in\mathcal C_{B_j,B_k}$. It means
$q_{mn}^{B_j,B_k}(\sigma)\geq0$ for all $m$ and $n$ by the definition of $\mathcal{C}_{B_j,B_k}$.
Eq.~\eqref{eq:exchangeKD} implies
$q_{nm}^{B_k,B_j}(\sigma)
=q_{mn}^{B_j,B_k}(\sigma)\geq0$. By the arbitrariness of $\sigma$,
$\mathcal C_{B_j,B_k}\subseteq\mathcal C_{B_k,B_j}$.
Similarly, $\mathcal{C}_{B_k,B_j}\subseteq \mathcal{C}_{B_j,B_k}$, so
$\mathcal C_{B_j,B_k}=\mathcal C_{B_k,B_j}$. By the definition of the trace-norm measure of KD nonclassicality,
\begin{align*}
M_{\mathrm{tr}}^{B_k,B_j}(\rho)
&=\min_{\sigma\in\mathcal C_{B_k,B_j}}
\|\rho-\sigma\|_1\\
&=\min_{\sigma\in\mathcal C_{B_j,B_k}}
\|\rho-\sigma\|_1
=M_{\mathrm{tr}}^{B_j,B_k}(\rho).
\end{align*}
This proves Eq.~\eqref{eq:exchange}.
\end{proof}

For any unitary operator $V$ on $\mathcal H_B$, define the
transformed bases
$VB_j=\{V\ket{b_m^{(j)}}\}_{m=1}^{d}$ and
$VB_k=\{V\ket{b_n^{(k)}}\}_{n=1}^{d}$. A measure $M^{B_j,B_k}$ is said to be
unitary-covariant if
\begin{equation}
M^{VB_j,VB_k}(V\rho V^\dagger)
= M^{B_j,B_k}(\rho).
\label{eq:unitary_covariance}
\end{equation}
We have the following conclusion, see proof in Appendix~\ref{app:lemma2}.

\begin{lemma}
\label{lem:convexityCovariance}
For any basis pair \((B_j, B_k)\), the measures
$M_{\gamma}^{B_j,B_k}$ are convex and
unitary-covariant, where $\gamma\in\{\ell_1,\mathrm{tr}\}$.
\end{lemma}

\section{Complementarity Relations}
\label{sec:complementarity}

Complementarity relations w.r.t. MUBs have been studied for quantum coherence~\cite{cheng2015} and quantum imaginarity~\cite{wei2024imaginarity}.
For KD nonclassicality, obtaining a tight analytical complementarity bound is generally challenging for several reasons.
First, although complete sets of MUBs are unique up to equivalence for $2\leq d\leq 5$~\cite{brierley2010mubs}, the equivalence relations among different sets of MUBs in higher dimensions are not yet fully understood, making it difficult to derive tight complementarity bounds valid for any complete set of MUBs.
Second, while the sets of KD classical states have been characterized for some pairs of bases, such as certain pairs related by a discrete Fourier transform~\cite{langrenez2024characterizing,yang2024geometry,de2025kirkwood,cai2026directedgraph}, obtaining a general explicit characterization for arbitrary pairs of MUBs remains challenging. 
This poses an additional difficulty for the trace-norm measure, whose evaluation requires a minimization over the corresponding set of KD classical states.
Third, even for a fixed set of MUBs, deriving
a tight complementarity bound requires maximizing
the sum of KD nonclassicality measures for different
pairs of bases over the same quantum state.
A state that maximizes the KD nonclassicality for
one pair needs not to maximize it for the other pairs.
Therefore, this optimization is challenging even
in low-dimensional systems and becomes increasingly
difficult as the system dimension increases.
In view of these difficulties, previous studies employed numerical calculations to obtain the complementarity bounds in low-dimensional systems.

For qubit states, Hu \textit{et al.}~\cite{hu2025} derived a numerical bound for the complementarity relation w.r.t. a complete set of MUBs, namely the three Pauli bases, denoted by $B_1,B_2,B_3$. The three $\ell_1$-norm measures of KD nonclassicality, i.e., $M_{\ell_1}^{B_1,B_2}$, $M_{\ell_1}^{B_2,B_3}$ and $M_{\ell_1}^{B_3,B_1}$, satisfy
\begin{equation}
M_{\ell_1}^{B_1,B_2}(\rho)
+
M_{\ell_1}^{B_2,B_3}(\rho)
+
M_{\ell_1}^{B_3,B_1}(\rho)
\leq 0.8533712
\label{eq:qubit_l1_complementarity}
\end{equation}
for any qubit state $\rho$.

Employing the same three MUBs,
Zheng \textit{et al.}~\cite{zheng2026} obtained the
complementarity relation based on the trace-norm measure,
\begin{equation}
M_{\mathrm{tr}}^{B_1,B_2}(\rho)
+
M_{\mathrm{tr}}^{B_2,B_3}(\rho)
+
M_{\mathrm{tr}}^{B_3,B_1}(\rho)
\leq
\sqrt{\frac{27-12\sqrt{3}}{2}}
\label{eq:qubit_tr_complementarity}
\end{equation}
for qubit states. They further considered qutrit states and chose a complete set of MUBs, $\mathcal{B}=\{B_i\}_{i=1}^{4}$.
For this set, numerical calculations yielded the following complementarity bound for the trace-norm measure of KD nonclassicality,
\begin{equation}
\sum_{1\leq j<k\leq 4}
M_{\mathrm{tr}}^{B_j,B_k}(\rho)
\leq 6
\label{eq:qutrit_tr_complementarity}
\end{equation}
for any qutrit state $\rho$.

To the best of our knowledge, complementarity relations
for the $\ell_1$-norm (trace-norm) measure of KD
nonclassicality have been established only for dimension
$d=2$ ($d=2,3$). As the system dimension increases, such numerical calculations become increasingly challenging. In this paper, we therefore derive analytical complementarity bounds on both measures in higher-dimensional systems for any complete set of MUBs.

\subsection{Relations between the $\ell_1$-norm measures
of KD nonclassicality and quantum coherence}

Let $\mathcal B=\{B_i\}_{i=1}^{l}$ ($l\geq 2$)
be any set of MUBs in a $d$-dimensional quantum
system. Then, for any two distinct bases
$B_j,B_k\in\mathcal B$,
\begin{equation}
\lvert\braket{b_m^{(j)}|b_n^{(k)}}\rvert^2
=
\frac{1}{d}
\quad (m,n=1,\ldots,d).
\label{eq:mub}
\end{equation}
The sum of the $\ell_1$-norm coherences over the
bases in $\mathcal B$, i.e., $\sum_{j=1}^{l}C_j(\rho)$, is called a $\mathcal B$-coherence measure~\cite{wang2022multibasis}, where $C_j(\rho)=\sum_{m\neq n}
|\langle b_m^{(j)}|\rho|b_n^{(j)}\rangle|$ is the $\ell_1$-norm of coherence
of $\rho$ on the basis $B_j$ and $\rho\in\mathcal D(\mathcal H_B)$. 
The following theorem establishes a complementarity bound on the \(\ell_1\)-norm measure of KD nonclassicality, expressed in terms of the \(\mathcal B\)-coherence measure.

\begin{theorem}
\label{lem:l1_coherence_general}
Suppose $\mathcal B=\{B_i\}_{i=1}^{l}$ with
$l\geq 2$ is any set of MUBs in an arbitrary $d$-dimensional system.
For any $\rho\in\mathcal D(\mathcal H_B)$,
\begin{equation}
\begin{aligned}
\sum_{1\leq j<k\leq l}M_{\ell_1}^{B_j,B_k}(\rho)
&\leq \frac{1}{2}\sum_{1\leq j<k\leq l}
\min\{C_j(\rho),C_k(\rho)\}\\
&\leq \frac{l-1}{4}\sum_{j=1}^{l}C_j(\rho),
\end{aligned}
\label{eq:lem2}
\end{equation}
where the equality holds in both inequalities
if and only if $\rho=I/d$, with $I$ being the identity
operator.
\end{theorem}

\begin{proof}
For any two distinct bases $B_j,B_k\in\mathcal{B}$,
the following inequality holds,
\begin{equation}
\begin{aligned}
\sum_{n=1}^{d}|q_{mn}^{B_j,B_k}(\rho)|
&=\frac{1}{\sqrt{d}}\sum_{n=1}^{d}
|\langle b_m^{(j)}|\rho|b_n^{(k)}\rangle|\\
&\leq
\left(\sum_{n=1}^{d}
|\langle b_m^{(j)}|\rho|b_n^{(k)}\rangle|^2\right)^{1/2}\\
&=
\left(\sum_{n=1}^{d}
\langle b_m^{(j)}|\rho|b_n^{(k)}\rangle
\langle b_n^{(k)}|\rho|b_m^{(j)}\rangle\right)^{1/2}\\
&=
\left(\sum_{n=1}^{d}
|\langle b_m^{(j)}|\rho|b_n^{(j)}\rangle|^2\right)^{1/2},
\end{aligned}
\label{eq:24}
\end{equation}
where the inequality is due to the Cauchy-Schwarz inequality,
and the last equality follows from the completeness of the bases $B_j$ and $B_k$, i.e., 
$\sum_{n=1}^{d}\ket{b_n^{(k)}}\bra{b_n^{(k)}}=\sum_{n=1}^{d}\ket{b_n^{(j)}}\bra{b_n^{(j)}}$.

Summing \eqref{eq:24} over $m$ and using
Eq.~\eqref{eq:ml1} together with
$\operatorname{Tr}\rho=1$, we obtain
\begin{equation}
\begin{aligned}
&M_{\ell_1}^{B_j,B_k}(\rho)\\
&\leq\sum_{m=1}^{d}\left[
\left(\sum_{n=1}^{d}
|\langle b_m^{(j)}|\rho|b_n^{(j)}\rangle|^2\right)^{1/2}
-\langle b_m^{(j)}|\rho|b_m^{(j)}\rangle
\right]\\
&=\sum_{m=1}^{d}
\frac{
\displaystyle\sum_{\substack{n=1\\n\neq m}}^{d}
|\langle b_m^{(j)}|\rho|b_n^{(j)}\rangle|^2
}{
\displaystyle\left(\sum_{n=1}^{d}
|\langle b_m^{(j)}|\rho|b_n^{(j)}\rangle|^2\right)^{1/2}
+\langle b_m^{(j)}|\rho|b_m^{(j)}\rangle
},
\end{aligned}
\label{eq:l1_rationalized}
\end{equation}
where the equality follows by rationalizing the square root.
Note that for fixed $m$, the denominator is independent of the summation index $n$, and
\begin{equation}
\begin{aligned}
&\frac{
|\langle b_m^{(j)}|\rho|b_n^{(j)}\rangle|^2
}{
\displaystyle\left(\sum_{n=1}^{d}
|\langle b_m^{(j)}|\rho|b_n^{(j)}\rangle|^2
\right)^{1/2}
+\langle b_m^{(j)}|\rho|b_m^{(j)}\rangle
}\\
&\leq
\frac{
|\langle b_m^{(j)}|\rho|b_n^{(j)}\rangle|^2
}{
|\langle b_m^{(j)}|\rho|b_n^{(j)}\rangle|
+\langle b_m^{(j)}|\rho|b_m^{(j)}\rangle
}.
\end{aligned}
\label{eq:l1_termwise_bound}
\end{equation}
Thus
\begin{equation}
\begin{aligned}
M_{\ell_1}^{B_j,B_k}(\rho)
\leq
\displaystyle\sum_{\substack{n\neq m}}^{d}
\frac{
|\langle b_m^{(j)}|\rho|b_n^{(j)}\rangle|^2
}{
|\langle b_m^{(j)}|\rho|b_n^{(j)}\rangle|
+\langle b_m^{(j)}|\rho|b_m^{(j)}\rangle
}.
\end{aligned}
\label{eq:l1_summed_termwise_bound}
\end{equation}
Rewriting the sum over $n\neq m$ as a sum over $m<n$, we
obtain
\begin{equation}
\begin{aligned}
&M_{\ell_1}^{B_j,B_k}(\rho)\\
&\leq
\sum_{1\leq m<n\leq d}\left[
\frac{
|\langle b_m^{(j)}|\rho|b_n^{(j)}\rangle|^2
}{
|\langle b_m^{(j)}|\rho|b_n^{(j)}\rangle|
+\langle b_m^{(j)}|\rho|b_m^{(j)}\rangle
}\right.\\
&\qquad+
\left.
\frac{
|\langle b_m^{(j)}|\rho|b_n^{(j)}\rangle|^2
}{
|\langle b_m^{(j)}|\rho|b_n^{(j)}\rangle|
+\langle b_n^{(j)}|\rho|b_n^{(j)}\rangle
}\right].
\end{aligned}
\label{eq:l1_rationalization}
\end{equation}

For nonzero diagonal entries of $\rho$, the Cauchy-Schwarz inequality yields
\begin{equation}
\langle b_m^{(j)}|\rho|b_m^{(j)}\rangle
\geq
\frac{
|\langle b_m^{(j)}|\rho|b_n^{(j)}\rangle|^2
}{
\langle b_n^{(j)}|\rho|b_n^{(j)}\rangle
}.
\label{eq:l1_psd_bound}
\end{equation}
Substituting \eqref{eq:l1_psd_bound} into
\eqref{eq:l1_rationalization}, we obtain
\[
\begin{aligned}
M_{\ell_1}^{B_j,B_k}(\rho)
&\leq\sum_{1\leq m<n\leq d}
|\langle b_m^{(j)}|\rho|b_n^{(j)}\rangle|\\
&=\frac12 C_j(\rho).
\end{aligned}
\]
Then
$M_{\ell_1}^{B_j,B_k}(\rho)\leq C_k(\rho)/2$
since $M_{\ell_1}^{B_j,B_k}(\rho)
=M_{\ell_1}^{B_k,B_j}(\rho)$
by Lemma~\ref{lem:basis_exchange}. Therefore,
\begin{equation}
M_{\ell_1}^{B_j,B_k}(\rho)
\leq\frac12\min\{C_j(\rho),C_k(\rho)\}.
\label{eq:25}
\end{equation}
Summing \eqref{eq:25} over $j<k$, we obtain
\begin{equation}
\begin{aligned}
\sum_{1\leq j<k\leq l}M_{\ell_1}^{B_j,B_k}(\rho)
&\leq\frac12\sum_{j<k}
\min\{C_j(\rho),C_k(\rho)\}\\
&\leq\frac14\sum_{j<k}
(C_j(\rho)+C_k(\rho))\\
&=\frac{l-1}{4}\sum_{j=1}^{l}C_j(\rho).
\end{aligned}
\label{eq:26}
\end{equation}

Finally, we show that this bound can be attained.
If $C_j(\rho)>0$, there exists $m$ $(\neq n)$ such that
$\langle b_m^{(j)}|\rho|b_n^{(j)}\rangle\neq 0$.
By \eqref{eq:l1_psd_bound}, we have
$\langle b_m^{(j)}|\rho|b_m^{(j)}\rangle>0$.
Hence, in this case,
$(\sum_{n=1}^{d}|\langle b_m^{(j)}|\rho|b_n^{(j)}\rangle|^2)^{1/2}
>|\langle b_m^{(j)}|\rho|b_n^{(j)}\rangle|$
in \eqref{eq:l1_termwise_bound}, which makes
the inequality \eqref{eq:l1_summed_termwise_bound}
strict. Therefore, we obtain
$M_{\ell_1}^{B_j,B_k}(\rho)<C_j(\rho)/2$.

The equality in the second inequality of
\eqref{eq:lem2} requires
$C_1(\rho)=\cdots=C_l(\rho)$.
Under this condition, if $C_j(\rho)>0$ for some $j$,
the first inequality in \eqref{eq:lem2} is strict
by the discussion above.
Therefore, equality holds in both inequalities
only if $C_j(\rho)=0$ for all $j$.
This implies that $\rho$ is diagonal in each basis
of $\mathcal{B}$. Thus $\rho=I/d$ since $l\geq 2$.
Conversely, for $\rho=I/d$, both inequalities
in \eqref{eq:lem2} become equalities.
This completes the proof.
\end{proof}

In particular, in a system with dimension $d=p^r$, there exists a complete set of $d+1$
MUBs~\cite{wootters1989}. If $l=d+1$ in Theorem~\ref{lem:l1_coherence_general}, we obtain the following relation for any complete set $\mathcal{B}=\{B_i\}_{i=1}^{d+1}$ of MUBs,
\begin{equation}
\begin{aligned}
\sum_{1\leq j<k\leq d+1}M_{\ell_1}^{B_j,B_k}(\rho)
&\leq \frac12\sum_{1\leq j<k\leq d+1}
\min\{C_j(\rho),C_k(\rho)\}\\
&\leq \frac{d}{4}\sum_{j=1}^{d+1}C_j(\rho),
\end{aligned}
\label{eq:23}
\end{equation}
where the equality holds in both inequalities
if and only if $\rho=I/d$.

Theorem~\ref{lem:l1_coherence_general} provides
complementarity bounds for arbitrary quantum states.
For pure states, a tighter bound can be obtained.

\begin{theorem}
\label{lem:pure_l1_coherence}
Suppose $\mathcal{B}=\{B_i\}_{i=1}^{l}$ with $l\geq 2$ is an arbitrary set of MUBs in a $d$-dimensional system. For any pure state $\rho_\psi=\ket{\psi}\bra{\psi}$,
\begin{equation}
\begin{aligned}
&\sum_{1\leq j<k\leq l}
M_{\ell_1}^{B_j,B_k}(\rho_\psi)\\
&\quad\leq
\frac{l-1}{2\sqrt{d}}\sum_{j=1}^{l}C_j(\rho_\psi)
-\frac{l(l-1)(\sqrt{d}-1)}{2\sqrt{d}},
\end{aligned}
\label{eq:pure_l1_coherence_general}
\end{equation}
where the equality holds if and only if
$C_1(\rho_\psi)=\cdots=C_l(\rho_\psi)$.
\end{theorem}

\begin{proof}
For any pair $B_j,B_k\in\mathcal{B}$, it follows from the
definition of the KD distribution and Eq.~\eqref{eq:mub} that
\begin{align}
\lvert q_{mn}^{B_j,B_k}(\rho_{\psi})\rvert
&=
\lvert\braket{b_n^{(k)}|b_m^{(j)}}\rvert
\lvert\braket{b_m^{(j)}|\psi}\rvert
\lvert\braket{\psi|b_n^{(k)}}\rvert
\nonumber\\
&=
\frac{1}{\sqrt{d}}
\lvert\braket{b_m^{(j)}|\psi}\rvert
\lvert\braket{b_n^{(k)}|\psi}\rvert.
\label{eq:pure_KD_entry}
\end{align}
Set $R_j:=\sum_{m=1}^{d}|\braket{b_m^{(j)}|\psi}|$
for each $j=1,\ldots,l$.
Summing Eq.~\eqref{eq:pure_KD_entry} over $m$ and $n$ and
using Eq.~\eqref{eq:ml1}, we have
\begin{equation}
M_{\ell_1}^{B_j,B_k}(\rho_{\psi})
=
\frac{R_jR_k}{\sqrt{d}}-1.
\label{eq:pure_l1_measure}
\end{equation}
Hence
\begin{equation}
\sum_{j<k}
M_{\ell_1}^{B_j,B_k}(\rho_{\psi})
=
\frac{1}{\sqrt{d}}
\sum_{j<k}R_jR_k
-\frac{l(l-1)}{2}.
\label{eq:pure_l1_sum}
\end{equation}

By the Cauchy-Schwarz inequality, we have
\begin{equation}
\sum_{j<k}R_jR_k
=\frac{1}{2}\left[\left(\sum_{j=1}^{l}R_j\right)^2
-\sum_{j=1}^{l}R_j^2\right]
\leq\frac{l-1}{2}\sum_{j=1}^{l}R_j^2.
\label{eq:pair_Rj_bound}
\end{equation}

In fact, $R_j^2$ is given by the $\ell_1$-norm of coherence,
\begin{align}
R_j^2
&=
\sum_{m=1}^{d}
\lvert\braket{b_m^{(j)}|\psi}\rvert^2
+
\sum_{m\neq n}
\lvert\braket{b_m^{(j)}|\psi}\rvert
\lvert\braket{b_n^{(j)}|\psi}\rvert
\nonumber\\
&=
1+C_j(\rho_\psi).
\label{eq:Rj_coherence}
\end{align}
Combining \eqref{eq:pure_l1_sum},
\eqref{eq:pair_Rj_bound} and
\eqref{eq:Rj_coherence}, we obtain the inequality
\eqref{eq:pure_l1_coherence_general}.
The equality holds in \eqref{eq:pair_Rj_bound}
if and only if $R_1=\cdots=R_l$,
which is equivalent to the equality condition in
\eqref{eq:pure_l1_coherence_general}
by Eq.~\eqref{eq:Rj_coherence}.
\end{proof}

Similar to \eqref{eq:23}, for \(d=p^r\) we set \(l=d+1\) in Theorem~\ref{lem:pure_l1_coherence}. This yields the following relation for any complete set \(\mathcal{B}=\{B_i\}_{i=1}^{d+1}\) of MUBs,
\begin{equation}
\begin{aligned}
&\sum_{1\leq j<k\leq d+1}
M_{\ell_1}^{B_j,B_k}(\rho_\psi)\\
&\quad\leq
\frac{\sqrt{d}}{2}\sum_{j=1}^{d+1}C_j(\rho_\psi)
-\frac{(d+1)(d-\sqrt{d})}{2},
\end{aligned}
\label{eq:pure_l1_coherence_bound}
\end{equation}
where the equality holds if and only if
$C_1(\rho_\psi)=\cdots=C_{d+1}(\rho_\psi)$.

In fact, pure states satisfying the equality
condition in Theorem~\ref{lem:pure_l1_coherence}
do exist. For complete sets of MUBs in
prime-power dimensions,
MUB-balanced states provide such examples.
A pure state is called MUB-balanced w.r.t. a complete set of MUBs if its
measurement probability distributions in
all $d+1$ bases are identical up to
permutations~\cite{amburg2014}.
For such states, $R_1=\cdots=R_{d+1}$,
which implies
$C_1(\rho_\psi)=\cdots=C_{d+1}(\rho_\psi)$
by Eq.~\eqref{eq:Rj_coherence}.
Such states were constructed by Wootters
and Sussman for $d=2^r$~\cite{woottersSussman2007},
and by Amburg \textit{et al.} for
prime-power dimensions satisfying
$d=3\pmod{4}$~\cite{amburg2014}.

For incomplete MUB sets in arbitrary dimension $d$,
if there exists another basis $B_{l+1}=\{\ket{b_m^{(l+1)}}\}_{m=1}^{d}$
that is mutually unbiased with the $l$ bases in \(\mathcal{B}=\{B_i\}_{i=1}^{l}\), any basis vector $\ket{b_m^{(l+1)}}$ of $B_{l+1}$ can serve as the pure state $\ket{\psi}$ satisfying $C_1(\rho_\psi)=\cdots=C_l(\rho_\psi)$. 
For MUB sets that admit no such another basis, the construction of pure states satisfying the equality condition in Theorem~\ref{lem:pure_l1_coherence} requires further investigation.

\subsection{Complementarity relation for the $\ell_1$-norm measure of KD nonclassicality}

The complementarity bounds obtained above depend on the quantum state $\rho$. We next derive bounds that depend only on the system dimension $d$ and hold for any complete set of MUBs $\mathcal{B}=\{B_i\}_{i=1}^{d+1}$. We assume that $d=p^r$, where $p$ is a prime and $r$ is a positive integer.
We first consider the $\ell_1$-norm measure of KD nonclassicality.

\begin{theorem}
\label{thm:l1_complementarity}
Suppose $\mathcal B=\{B_i\}_{i=1}^{d+1}$ is any complete set of MUBs. For any state $\rho\in\D(\mathcal{H}_B)$, the following complementarity relations hold for the $\ell_1$-norm measure of KD nonclassicality,
\begin{equation}
\sum_{1\leq j<k\leq d+1}
M_{\ell_1}^{B_j,B_k}(\rho)
\begin{cases}
\leq f_{\ell_1}(2) & \textup{for } d=2,\\[2mm]
< f_{\ell_1}(d)    & \textup{for } d>2,
\end{cases}
\label{eq:l1_complementarity}
\end{equation}
where
\begin{equation}
f_{\ell_1}(d)
=
\frac{1}{2}
\bigl[
(d+1)\sqrt{d}
+d(d-1)\sqrt{d+1}
-d(d+1)
\bigr].
\label{eq:fl1}
\end{equation}
\end{theorem}

\begin{proof}
We first consider the pure state
$\rho_\psi=\ket{\psi}\bra{\psi}$.
By \eqref{eq:pure_l1_coherence_bound}, it suffices to bound
$\sum_{j=1}^{d+1}C_j(\rho_\psi)$.
For any complete set of MUBs, the
complementarity relation for quantum coherence
established by Hu and Fan~\cite{hu2018} gives
\begin{equation}
\sum_{j=1}^{d+1}C_j(\rho_\psi)
\leq (d-1)\sqrt{d(d+1)}.
\label{eq:sum_cj}
\end{equation}
For $d>2$, this bound cannot be attained.
Combining this result with \eqref{eq:pure_l1_coherence_bound},
we obtain the upper bound in \eqref{eq:l1_complementarity}
for pure states, with strict inequality
when $d>2$.

Consider the general mixed state $\rho$ with a pure state
decomposition $\rho=\sum_i p_i\ket{\psi_i}\bra{\psi_i}$, where $p_i\geq0$ and $\sum_i p_i=1$. Using the convexity of the $\ell_1$-norm measure of KD
nonclassicality established in
Lemma~\ref{lem:convexityCovariance}, we have
\begin{align}
\sum_{j<k}M_{\ell_1}^{B_j,B_k}(\rho)
&\leq
\sum_i p_i
\sum_{j<k}
M_{\ell_1}^{B_j,B_k}
(\ket{\psi_i})
\nonumber\\
&\leq
\sum_i p_i f_{\ell_1}(d)
=
f_{\ell_1}(d).
\label{eq:mixed_l1_bound}
\end{align}
For $d>2$, the second inequality is also
strict, since the bound is strict for
every pure state.
This completes the proof.
\end{proof}

For $d=2$, the bound in
\eqref{eq:l1_complementarity} is tight. From
Eq.~\eqref{eq:fl1}, we have
$f_{\ell_1}(2)=3\sqrt{2}/2+\sqrt{3}-3
\approx0.8533712$.
It coincides with the numerically obtained bound in
\eqref{eq:qubit_l1_complementarity}, and the equality in \eqref{eq:l1_complementarity} holds if and only if
\begin{equation}
|\mathbf r\cdot\mathbf n_j|
=\frac{1}{\sqrt{3}}
\quad (j=1,2,3),
\label{eq:l1_equality_qubit}
\end{equation}
where $\mathbf r=(r_x,r_y,r_z)$ is the Bloch vector of $\rho$, $r_\alpha=\Tr(\rho\sigma_\alpha)$ and $\sigma_\alpha$ is the Pauli matrix for $\alpha=x,y,z$. 
Here, $\mathbf n_j$ is a unit vector along the measurement axis associated with $B_j$, namely, $B_j$ is the eigenbasis of $\mathbf n_j\cdot\boldsymbol\sigma$ with $\boldsymbol\sigma=(\sigma_x,\sigma_y,\sigma_z)$.

\subsection{Complementarity relation for the trace-norm measure of KD nonclassicality}

We next consider the trace-norm measure of KD
nonclassicality. It suffices to consider the sum of
$M_{\mathrm{tr}}^{B_j,B_k}(\rho)$ over $j<k$
(see Lemma~\ref{lem:basis_exchange}).
To obtain the corresponding complementarity relation,
we first establish the following lemma, see proof in Appendix~\ref{app:traceHS}.

\begin{lemma}
\label{lem:traceHS}
Let $X$ be a Hermitian operator on a $d$-dimensional Hilbert
space.
If $\operatorname{Tr}X=0$ and $X$ has at most one positive
eigenvalue, then
\begin{equation}
\|X\|_1
\leq
2\sqrt{\frac{d-1}{d}}\,\|X\|_2,
\label{eq:trace_HS}
\end{equation}
where
$\|X\|_2=\sqrt{\operatorname{Tr}(X^\dagger X)}$.
\end{lemma}

Applying Lemma~\ref{lem:traceHS}, we obtain the following complementarity relation based on the trace-norm measure.

\begin{theorem}
\label{th:compl-ralat-tr}
For any state $\rho\in\mathcal{D}(\mathcal{H}_B)$ and any complete set $\mathcal B=\{B_i\}_{i=1}^{d+1}$ of MUBs
in a system of prime-power dimension $d=p^r$, the following
complementarity relation holds for the trace-norm measure of
KD nonclassicality,
\begin{equation}
\sum_{1\leq j<k\leq d+1}
M_{\mathrm{tr}}^{B_j,B_k}(\rho)
<
f_{\mathrm{tr}}(d),
\label{eq:tr_complementarity}
\end{equation}
where
\begin{equation}
f_{\mathrm{tr}}(d)
=
(d-1)\sqrt{\frac{(d+1)(2d-1)}{2}}.
\label{eq:ftr}
\end{equation}
\end{theorem}

\begin{proof}
First, consider a pure state
$\rho_\psi=\ket{\psi}\bra{\psi}$. For a pair of distinct bases $(B_j,B_k)$, let
$\rho_j$ and $\rho_k$ be the postmeasurement states corresponding
to projective measurements in $B_j$ and $B_k$, respectively, that is,
\begin{equation}
\rho_j=\sum_{m=1}^d P_m^{(j)}\rho_\psi P_m^{(j)}
=\sum_{m=1}^d p_m^{(j)}P_m^{(j)},
\label{eq:postmeasurement}
\end{equation}
where $p_m^{(j)}=\Tr(P_m^{(j)}\rho_\psi)$ is the probability of
obtaining outcome $m$ for the projective measurement given by $B_j$, and likewise for $\rho_k$.

Since $B_j$ and $B_k$ are mutually unbiased, substituting
Eq.~\eqref{eq:postmeasurement} into Eq.~\eqref{eq:kd}, we obtain that
$q_{mn}^{B_j,B_k}(\rho_j)=p_m^{(j)}/d \geq 0$ and
$q_{mn}^{B_j,B_k}(\rho_k)=p_n^{(k)}/d \geq 0$. It means that both $\rho_j$ and $\rho_k$ are KD classical.
Then, the convex combination of $\rho_j$ and $\rho_k$, i.e., $t\rho_j+(1-t)\rho_k$ is KD classical for any $t\in[0,1]$. 

By the definition of the trace-norm measure of
KD nonclassicality, we have
\begin{equation}
M_{\mathrm{tr}}^{B_j,B_k}(\rho_\psi)
\leq
\|\rho_\psi-t\rho_j-(1-t)\rho_k\|_1
:=\|X_{jk}(t)\|_1.
\label{eq:candidate}
\end{equation}
The operator $X_{jk}(t)$ is Hermitian and traceless. Moreover, each vector $|v\rangle$
orthogonal to $|\psi\rangle$ satisfies
\begin{equation}
\braket{v|X_{jk}(t)|v}
=
-t\braket{v|\rho_j|v}
-(1-t)\braket{v|\rho_k|v}
\leq 0.
\label{eq:orthogonal_nonpositive}
\end{equation}

We now show that $X_{jk}(t)$ has at most one positive
eigenvalue. Suppose that $X_{jk}(t)$ has
at least two positive eigenvalues. Since $X_{jk}(t)$ is
Hermitian, there exist two orthonormal eigenvectors
$\ket{u_1}$ and $\ket{u_2}$ with eigenvalues
$\lambda_1,\lambda_2>0$. The two eigenvalues need not be distinct.
Then the two eigenvectors span a two-dimensional subspace. Notice that
the orthogonal complement space of $\ket{\psi}$ has dimension $d-1$. Thus,
there exists a nonzero vector in the intersection of the two spaces since they are
subspaces of a common $d$-dimensional space. Assume that $\ket{u}$ is such a nonzero  vector.
Then $\ket{u}=a\ket{u_1}+b\ket{u_2}$ for some $a$ and $b$ that are
not both zero. Hence, $\braket{u|X_{jk}(t)|u}
=\lambda_1|a|^2+\lambda_2|b|^2>0$,
which contradicts \eqref{eq:orthogonal_nonpositive}.
Therefore, $X_{jk}(t)$ has at most one positive eigenvalue.

Applying Lemma~\ref{lem:traceHS} and \eqref{eq:candidate}, we obtain that
\begin{equation}
M_{\mathrm{tr}}^{B_j,B_k}(\rho_\psi)
\leq
2\sqrt{\frac{d-1}{d}}\,\|X_{jk}(t)\|_2.
\label{eq:pairtracebound}
\end{equation}
Since $X_{jk}(t)$ is Hermitian, we have
$\|X_{jk}(t)\|_2^2=\Tr[X_{jk}(t)^2]$.
Expanding this trace, we have
\begin{equation}
\begin{aligned}
\|X_{jk}(t)\|_2^2
={}& \Tr(\rho_\psi^2)
+t^2\Tr(\rho_j^2)
+(1-t)^2\Tr(\rho_k^2) \\
&+2t(1-t)\Tr(\rho_j\rho_k)
-2t\Tr(\rho_\psi\rho_j) \\
&-2(1-t)\Tr(\rho_\psi\rho_k).
\end{aligned}
\label{eq:Xexpand}
\end{equation}

We now evaluate the terms in Eq.~\eqref{eq:Xexpand}.
Since $\rho_\psi$ is a pure state,
$\Tr(\rho_\psi^2)=1$. Moreover,
\[
\Tr(\rho_\psi\rho_j)
=
\Tr(\rho_j^2)
=
\sum_{m=1}^d [p_m^{(j)}]^2.
\]
Similarly, $\Tr(\rho_\psi\rho_k)=\sum_{m=1}^d [p_m^{(k)}]^2$.
Using Eqs.~\eqref{eq:postmeasurement} and \eqref{eq:mub},
we get
\[
\begin{aligned}
\Tr(\rho_j\rho_k)
&=
\sum_{m,n=1}^{d}
p_m^{(j)}p_n^{(k)}
\Tr(P_m^{(j)}P_n^{(k)})\\
&=
\frac{1}{d}
\sum_{m,n=1}^{d}
p_m^{(j)}p_n^{(k)}
=
\frac{1}{d}.
\end{aligned}
\]

Substituting them into Eq.~\eqref{eq:Xexpand}, we obtain that
\begin{align}
\|X_{jk}(t)\|_2^2
={}&
1+\frac{2t(1-t)}{d}
-t(2-t)\Tr(\rho_j^2)
\notag\\
&-
(1-t^2)\Tr(\rho_k^2).
\label{eq:Xclosed}
\end{align}
Summing Eq.~\eqref{eq:Xclosed} over all pairs
$j\neq k$, we obtain
\begin{align}
\sum_{\substack{j,k=1\\j\neq k}}^{d+1}
\|X_{jk}(t)\|_2^2
={}&
d(d+1)
\Bigl(1+\frac{2t(1-t)}{d}\Bigr)
\notag\\
&-
d[t(2-t)+(1-t^2)]
\sum_{j=1}^{d+1}\Tr(\rho_j^2)
\notag\\
={}&
(d-1)[d-2t(1-t)],
\label{eq:Xsum}
\end{align}
where the second equality holds since $\sum_{j=1}^{d+1}\Tr(\rho_j^2)=1+\Tr(\rho_\psi^2)=2$ for the pure state $\rho_\psi$~\cite{cheng2015}.

According to Lemma~\ref{lem:basis_exchange}, we have
\begin{equation}
2\sum_{1\leq j<k\leq d+1}
M_{\mathrm{tr}}^{B_j,B_k}(\rho_\psi)
=
\sum_{\substack{1\leq j,k\leq d+1\\j\neq k}}
M_{\mathrm{tr}}^{B_j,B_k}(\rho_\psi).
\label{eq:ordered_unordered_tr}
\end{equation}
By \eqref{eq:pairtracebound},
\eqref{eq:Xsum} and
\eqref{eq:ordered_unordered_tr}, we have
\begin{align}
\sum_{1\leq j<k\leq d+1}
M_{\mathrm{tr}}^{B_j,B_k}(\rho_\psi)
&\leq
\sqrt{\frac{d-1}{d}}
\sum_{\substack{j,k=1\\j\neq k}}^{d+1}
\|X_{jk}(t)\|_2
\notag\\
&\leq
\sqrt{(d^2-1)
\sum_{\substack{j,k=1\\j\neq k}}^{d+1}
\|X_{jk}(t)\|_2^2}
\notag\\
&=
(d-1)\sqrt{(d+1)[d-2t(1-t)]},
\label{eq:trace_t}
\end{align}
where the second inequality follows from the Cauchy-Schwarz inequality.
For $t\in[0,1]$, $t(1-t)$ attains its maximum at $t=1/2$.
Therefore, the right-hand side of \eqref{eq:trace_t} attains
its minimum at $t=1/2$. However, the conditions on equalities in the above derivation cannot hold simultaneously in general. Hence, we obtain \eqref{eq:tr_complementarity}
for pure states.

Finally, for the mixed state 
$\rho=\sum_i p_i\ket{\psi_i}\bra{\psi_i}$,
where $p_i\geq0$ and $\sum_i p_i=1$, using the convexity of the trace-norm measure established in Lemma~\ref{lem:convexityCovariance}, 
we have
\begin{align}
\sum_{1\leq j<k\leq d+1}
M_{\mathrm{tr}}^{B_j,B_k}(\rho)
&\leq
\sum_i p_i
\sum_{1\leq j<k\leq d+1}
M_{\mathrm{tr}}^{B_j,B_k}(\ket{\psi_i})
\notag\\
&<
\sum_i p_i f_{\mathrm{tr}}(d)
=
f_{\mathrm{tr}}(d).
\label{eq:tracemixed}
\end{align}
This completes the proof.
\end{proof}

For $d=2$ and $d=3$, the complementarity bounds of
Zheng \textit{et al.}~\cite{zheng2026} given in
\eqref{eq:qubit_tr_complementarity} and
\eqref{eq:qutrit_tr_complementarity} are tighter than
the bound in \eqref{eq:ftr}. Nevertheless,
although Theorem~\ref{th:compl-ralat-tr} does not yield
a tight bound, it provides an analytical complementarity
relation that holds for any complete set of MUBs in
systems of arbitrary prime-power dimension $d=p^r$.
Moreover, this bound can still be used to detect NAKDNC,
as demonstrated in Sec.~\ref{sec:KD nonlocal advantage}.

\section{NAKDNC in High-Dimensional States}
\label{sec:KD nonlocal advantage}

To investigate NAKDNC, consider a bipartite state
$\rho^{AB}\in\mathcal D(\mathcal H_A\otimes\mathcal H_B)$
shared by Alice and Bob. Here, $\mathcal H_A$ is of arbitrary finite dimension, whereas $\mathcal H_B$ is of prime-power dimension
$d=p^r$. Assume that $\mathcal P_A$ is a collection of $d(d+1)/2$ arbitrary projective measurements $\Pi^A_{jk}$, i.e., $\mathcal P_A=\{\Pi^A_{jk}\}_{1\leq j<k\leq d+1}$. Alice performs a projective measurement $\Pi^A_{jk}=\{\Pi^A_{a|jk}\}_a \in \mathcal P_A$ on her subsystem $A$, where $a$ labels the measurement outcome and
$\Pi^A_{a|jk}$ is the projector associated with outcome $a$.
The projectors satisfy
$\Pi^A_{a|jk}\Pi^A_{a'|jk}=\delta_{aa'}\Pi^A_{a|jk}$
and $\sum_a\Pi^A_{a|jk}=I_A$.
Alice's measurements generate ensembles of conditional states
$\mathcal E^B_{jk}=\{p_{a|jk},\rho^B_{a|jk}\}_a$
on Bob's subsystem $B$.
The probability that Alice obtains outcome $a$ is given by
\begin{equation}
p_{a|jk}
=
\Tr\bigl[(\Pi^A_{a|jk}\otimes I_B)\rho^{AB}\bigr].
\label{eq:outcomeProbability}
\end{equation}
The conditional state on Bob's subsystem is
\begin{equation}
\rho^B_{a|jk}
=
\frac{
\Tr_A\bigl[
(\Pi^A_{a|jk}\otimes I_B)\rho^{AB}
\bigr]
}{
p_{a|jk}
}.
\label{eq:conditionalState}
\end{equation}
Note that for any measurement $\Pi^A_{jk}$ performed by Alice, there is a corresponding ensemble $\mathcal E^B_{jk}$. For the set $\mathcal P_A$, there will be $d(d+1)/2$ ensembles.
We next quantify the average KD
nonclassicality of these ensembles.

Suppose that $\mathcal B=\{B_i\}_{i=1}^{d+1}$ is a complete set of
$d+1$ MUBs on $\mathcal H_B$. There are $d(d+1)/2$ distinct basis pairs
$\{(B_j,B_k)\}_{1\leq j<k\leq d+1}$ taken from $\mathcal B$.
Then, the average KD nonclassicality of the ensemble
$\mathcal E^B_{jk}$ w.r.t. the basis pair $(B_j,B_k)$ is
$\sum_a p_{a|jk}M_\gamma^{B_j,B_k}(\rho^B_{a|jk})$,
where $\gamma\in\{\ell_1,\mathrm{tr}\}$.
Summing over all basis pairs and maximizing
over all choices of
$\mathcal B$ and $\mathcal P_A$ leads to
the functional
\begin{equation}
\mathcal N_\gamma^{A\rightarrow B}(\rho^{AB})
:=
\max_{\mathcal B,\mathcal P_A}
\sum_{1\leq j<k\leq d+1}\sum_a
p_{a|jk}
M_\gamma^{B_j,B_k}(\rho^B_{a|jk}),
\label{eq:maximumTotalAveragedKDNC}
\end{equation}
where the superscript $A\to B$ indicates that the projective
measurements are performed on subsystem $A$, while the
KD nonclassicality of the conditional states is evaluated on subsystem $B$. We refer to $\mathcal N_{\ell_1}^{A\to B}$
and $\mathcal N_{\mathrm{tr}}^{A\to B}$
as the NAKDNC functionals.
As shown in Appendix~\ref{app:rankOneReduction}, it suffices
to restrict the maximization over rank-one
projective measurements $\mathcal P_A$.

In fact, the functional $\mathcal N_{\gamma}^{A\to B}$ is invariant
under arbitrary local unitary transformations, see proof in Appendix~\ref{app:localUnitaryInvariance}.

\begin{proposition}
\label{thm:localUnitaryInvariance}
Let $U_A$ and $V_B$ be arbitrary unitary operators acting
on $\mathcal{H}_A$ and $\mathcal{H}_B$, respectively, and
$\widetilde{\rho}^{AB} =(U_A\otimes V_B)\rho^{AB}
(U_A^\dagger\otimes V_B^\dagger)$.
Then
$\mathcal{N}_{\gamma}^{A\rightarrow B}(\widetilde{\rho}^{AB})
=\mathcal{N}_{\gamma}^{A\rightarrow B}(\rho^{AB})$,
where $\gamma\in\{\ell_1,\mathrm{tr}\}$.
\end{proposition}

For any $\gamma\in\{\ell_1,\mathrm{tr}\}$,
if $\mathcal N_\gamma^{A\to B}(\rho^{AB})$
violates the complementarity bound $f_\gamma(d)$
from Sec.~\ref{sec:complementarity}, i.e.,
\begin{equation}
\label{eq:KD-Nonlocal-Advan}
    \mathcal N_\gamma^{A\to B}(\rho^{AB})>f_\gamma(d),
\end{equation}
we say that the state $\rho^{AB}$ has NAKDNC.
The NAKDNC can be exploited to detect quantum steering.

\begin{theorem}
\label{thm:NAKDNCsteering}
If the inequality \eqref{eq:KD-Nonlocal-Advan} holds for any $\gamma\in\{\ell_1,\mathrm{tr}\}$, then
$\rho^{AB}$ is steerable from $A$ to $B$.
\end{theorem}

\begin{proof}
By using the local hidden state models, previous studies
have shown that unsteerable states cannot exhibit
NAKDNC~\cite{zheng2026,hu2025}.
Following this approach, the convexity of the KD
nonclassicality measures in
Lemma~\ref{lem:convexityCovariance}, together with
the complementarity relations in
Theorems~\ref{thm:l1_complementarity} and
\ref{th:compl-ralat-tr}, implies
that any unsteerable state satisfies
$\mathcal{N}_{\gamma}^{A\to B}(\rho^{AB})
\leq f_{\gamma}(d)$.
Thus, any state satisfying \eqref{eq:KD-Nonlocal-Advan}
is steerable from $A$ to $B$.
\end{proof}

Theorem~\ref{thm:NAKDNCsteering} shows that NAKDNC captures a kind of quantum correlation that is stronger than quantum steering. Since quantum steering is stronger than quantum entanglement~\cite{wiseman2007}, NAKDNC is also stronger than quantum entanglement.

As an explicit example, we consider the two-qudit isotropic state, 
\begin{equation}
\rho_I(x)
=
\frac{1-x}{d^2-1}I_{d^2}
+
\frac{d^2x-1}{d^2-1}
\ket{\Phi_d}\bra{\Phi_d}
~~~ (0\leq x\leq 1),
\label{eq:isotropic}
\end{equation}
where $I_{d^2}$ is the identity operator on
$\mathcal H_A\otimes\mathcal H_B$ and
$|\Phi_d\rangle=\frac{1}{\sqrt{d}}\sum_{n=0}^{d-1}|n\rangle_A|n\rangle_B$.

To calculate $\mathcal N_{\gamma}^{A\to B}(\rho_I(x))$, we first determine Bob's
conditional states after Alice's projective measurements.
For each pair $(B_j,B_k)$, suppose that Alice performs the projective
measurement $\{|u_{a|jk}\rangle\langle u_{a|jk}|\}_{a=1}^d$ on $\rho_I(x)$. 
By Eq.~\eqref{eq:outcomeProbability}, the probability that
Alice obtains outcome $a$ is
$p_{a|jk}=\Tr[(|u_{a|jk}\rangle\langle u_{a|jk}|\otimes I_B)\rho_I(x)]
=1/d$.
By Eq.~\eqref{eq:conditionalState}, Bob's
conditional state is
\begin{equation}
\begin{aligned}
\rho^B_{a|jk}(x)
&=
\frac{d(1-x)}{d^2-1}I_d
+
\frac{d^2x-1}{d^2-1}
|u_{a|jk}^{*}\rangle\langle u_{a|jk}^{*}|,
\end{aligned}
\label{eq:conditional-isotropic}
\end{equation}
where $|u_{a|jk}^{*}\rangle$ denotes the complex conjugate of
$|u_{a|jk}\rangle$ in the computational basis.

When $d$ is an odd prime, for the trace-norm measure of KD nonclassicality, we obtain an analytical expression of $\mathcal{N}_{\mathrm{tr}}^{A\to B}$,
\begin{equation}
\mathcal{N}_{\mathrm{tr}}^{A\to B}
(\rho_I(x))
=
|d^2x-1|.
\label{eq:trace-isotropic}
\end{equation}
The details of the calculation are given in Appendix~\ref{app:traceIsotropic}.
The condition \eqref{eq:KD-Nonlocal-Advan} gives rise to $x>[1+f_{\mathrm{tr}}(d)]/d^2=:x_{\mathrm{tr}}^{(d)}$. It means that when $x>x_{\mathrm{tr}}^{(d)}$, $\rho_I(x)$ exhibits NAKDNC.

\begin{figure}[t]
\centering
\includegraphics[
    width=0.90\columnwidth,
    trim=0 0 -10bp 0
]{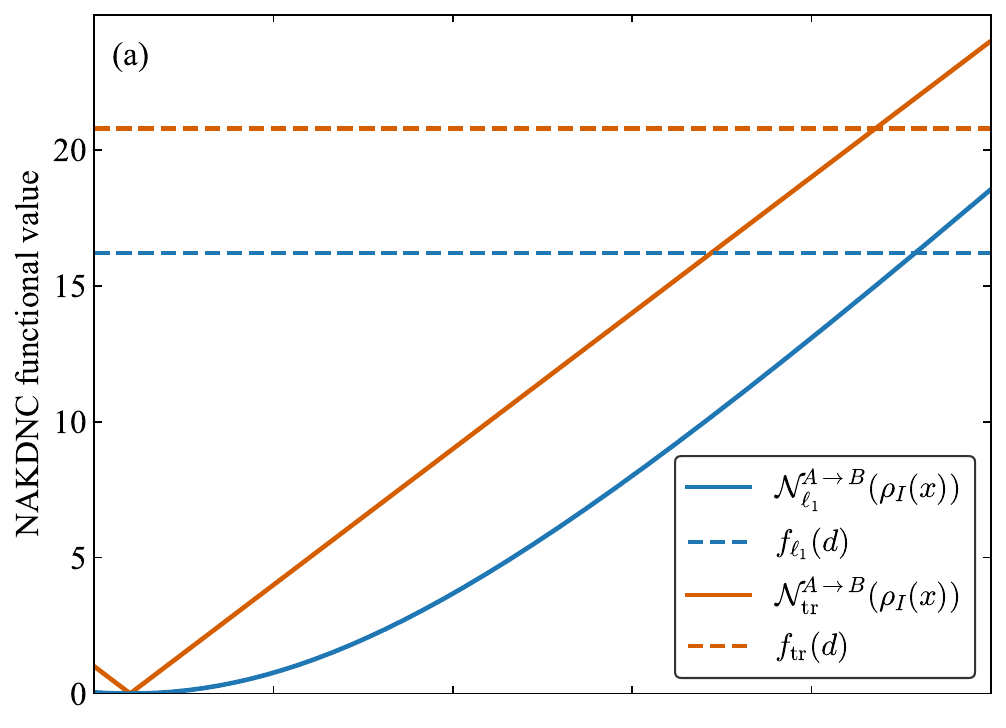}
\vspace{0.3cm}
\includegraphics[
    width=0.90\columnwidth
]{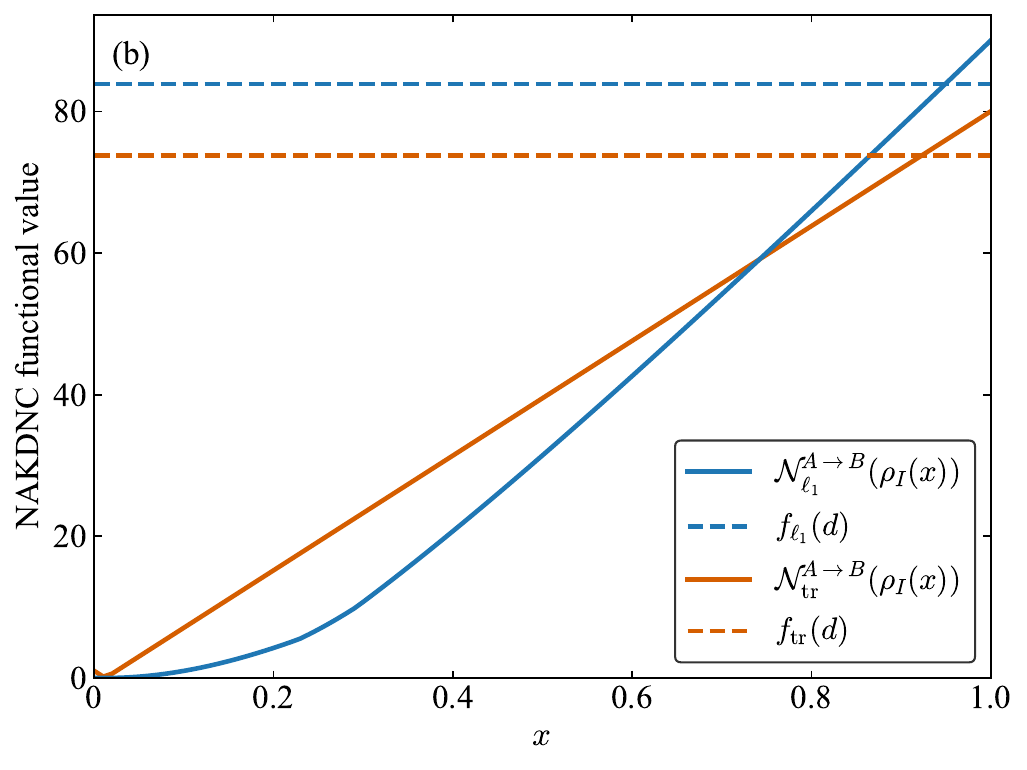}
\caption{
NAKDNC functional values for isotropic states with $d=5$ (a) and $d=9$ (b), respectively.
}
\label{fig:isotropic}
\end{figure}

Consider the two measures of KD nonclassicality for $d=5$. For the trace-norm measure,  $x_{\mathrm{tr}}^{(5)}=(1+12\sqrt{3})/25\approx0.8714$. 
For the $\ell_1$-norm measure, numerical evaluation shows that the inequality \eqref{eq:KD-Nonlocal-Advan} holds for $\gamma=\ell_1$ when $x>x_{\ell_1}^{(5)}\approx0.9156$. Therefore, for $d=5$, $\rho_I(x)$ exhibits NAKDNC if $x>0.8714$, see Fig.~\ref{fig:isotropic}(a).

For a prime power $d=9$, a complete set of MUBs contains ten bases. 
In our numerical evaluation,
Alice's rank-one projective measurements are restricted to those
defined by the same ten MUBs. 
Within this restricted
strategy, we obtain
$x_{\mathrm{tr}}^{(9)}\approx0.9229$
and $x_{\ell_1}^{(9)}\approx0.9492$.
Thus, $\rho_I(x)$ exhibits NAKDNC when $x>0.9229$. The numerical results are shown in Fig.~\ref{fig:isotropic}(b).

Our results are in consist with the ones from
\cite{wiseman2007}, \cite{horodecki1999reduction}
and \cite{collins2002bell}.
It has been shown that for $d=5$, $\rho_I(x)$ is
steerable from $A$ to $B$ for $x>0.3480$,
entangled for $x>0.2$, and Bell nonlocal for
$x\gtrsim 0.6997$; while for $d=9$, $\rho_I(x)$ is
steerable from $A$ to $B$ for $x>4861/20412$,
entangled for $x>1/9$, and Bell nonlocal for
$x\gtrsim 0.6850$.
Therefore, all states $\rho_I(x)$ exhibiting NAKDNC
are also steerable from $A$ to $B$, entangled,
and Bell nonlocal.

\section{Conclusion}
\label{sec:conclusion}

We have investigated the complementarity relations and NAKDNC in high-dimensional systems. 
We have established a state-dependent complementarity bound for the $\ell_1$-norm measure of KD
nonclassicality in terms of the $\ell_1$-norm of quantum coherence, valid for
arbitrary states and any set of MUBs in any
dimension. For pure states, this bound has been
further tightened. We then established
analytical complementarity bounds for two measures
of KD nonclassicality w.r.t. any complete set
of MUBs in prime-power dimensions, with bounds
depending only on the system dimension. 
For the $\ell_1$-norm measure, the bound is tight
for qubits, with all the qubit states that saturate
the bound characterized.
For the trace-norm measure, the corresponding
result extends the study of complementarity
relations beyond qubit and qutrit systems. Based on these complementarity relations, 
we introduced $\mathcal N_\gamma^{A\to B}$
to characterize NAKDNC. If $\mathcal N_\gamma^{A\to B}$ violates the bound $f_\gamma(d)$ for a state $\rho^{AB}$, then $\rho^{AB}$ must be steerable from $A$ to $B$, thereby witnessing the steerability of $\rho^{AB}$.

As an example, we studied the two-qudit isotropic states
and obtained an exact analytical expression of $\mathcal N_\gamma^{A\to B}$ 
associated with the trace-norm measure in odd prime dimensional systems.
For $d=5$ and $d=9$, our results indicate that, within the measurement strategies considered, the trace-norm criterion detects the quantum steering over a wider parameter
range than the $\ell_1$-norm criterion.

The NAKDNC criteria established here rely on
complementarity relations derived from complete sets of $d+1$ MUBs on Bob's subsystem, which are known to exist
in prime-power dimensions~\cite{wootters1989}.
The possibility of establishing analogous complementarity
relations and corresponding NAKDNC criteria for dimensions
beyond prime powers remains to be explored.

\begin{acknowledgments}
This work is supported by National Natural Science Foundation of China (Grant No.~12275212), Natural Science Foundation of Henan Province (Grant No.~252300420374) and the Youth Innovation Team of Shaanxi Universities (Grant No.~24JP177).
\end{acknowledgments}

\section*{Data availability}
All numerical results and figures in this article can be reproduced from the analytical expressions
and parameter values provided in the text. No external datasets were used.

\appendix

\section{Proof of Lemma~\ref{lem:convexityCovariance}}
\label{app:lemma2}

The convexity of the two measures~\cite{hu2025,zheng2026} and the unitary-covariance of the trace-norm measure~\cite{zheng2026} have been pointed out. For readability and completeness of the paper, we present their proof.

We first prove the convexity of the two measures. Let
$\rho_t=t\rho_1+(1-t)\rho_2$, where
$\rho_1,\rho_2\in\mathcal D(\mathcal H_B)$ and
$0\leq t\leq1$. 

For the $\ell_1$-norm measure, the linearity of the KD distribution and the
triangle inequality lead to
\begin{align*}
M_{\ell_1}^{B_j,B_k}(\rho_t)
&=
\sum_{m,n=1}^{d}
\bigl|
tq_{mn}^{B_j,B_k}(\rho_1)
+(1-t)q_{mn}^{B_j,B_k}(\rho_2)
\bigr|-1\\
&\leq
tM_{\ell_1}^{B_j,B_k}(\rho_1)
+(1-t)M_{\ell_1}^{B_j,B_k}(\rho_2).
\end{align*}

For the trace-norm measure, let
$\sigma_i\in\mathcal C_{B_j,B_k}$ be an optimal KD classical state satisfying
$M_{\mathrm{tr}}^{B_j,B_k}(\rho_i)
=\|\rho_i-\sigma_i\|_1$, where $i=1,2$. $\mathcal C_{B_j,B_k}$ is a convex set. It means
$t\sigma_1+(1-t)\sigma_2\in\mathcal C_{B_j,B_k}$. Therefore,
\begin{align*}
M_{\mathrm{tr}}^{B_j,B_k}(\rho_t)
&\leq
\bigl\|
t(\rho_1-\sigma_1)
+(1-t)(\rho_2-\sigma_2)
\bigr\|_1\\
&\leq
tM_{\mathrm{tr}}^{B_j,B_k}(\rho_1)
+(1-t)M_{\mathrm{tr}}^{B_j,B_k}(\rho_2).
\end{align*}
Thus, both measures are convex.

We next prove the unitary-covariance. 
The projectors onto the transformed basis vectors
$V\ket{b_m^{(j)}}$ and $V\ket{b_n^{(k)}}$
are $VP_m^{(j)}V^\dagger$ and
$VP_n^{(k)}V^\dagger$, respectively. By cyclicity of the trace, we have
\begin{align}
q_{mn}^{VB_j,VB_k}(V\rho V^\dagger)
&=
\Tr[
(VP_n^{(k)}V^\dagger)
(VP_m^{(j)}V^\dagger)
V\rho V^\dagger
]
\notag\\
&=
\Tr[
P_n^{(k)}P_m^{(j)}\rho
]
=
q_{mn}^{B_j,B_k}(\rho).
\label{eq:kdunitary}
\end{align}

For the $\ell_1$-norm measure,
Eq.~\eqref{eq:kdunitary} and the definition of
the measure imply
$M_{\ell_1}^{VB_j,VB_k}(V\rho V^\dagger)
=M_{\ell_1}^{B_j,B_k}(\rho)$.

For the trace-norm measure,
Eq.~\eqref{eq:kdunitary} implies
$\mathcal C_{VB_j,VB_k}
=\{V\sigma V^\dagger:
\sigma\in\mathcal C_{B_j,B_k}\}$.
By the unitary invariance of the trace norm, we have
\begin{align*}
M_{\mathrm{tr}}^{VB_j,VB_k}(V\rho V^\dagger)
&=
\min_{\sigma\in\mathcal C_{B_j,B_k}}
\|V(\rho-\sigma)V^\dagger\|_1\\
&=
\min_{\sigma\in\mathcal C_{B_j,B_k}}
\|\rho-\sigma\|_1
=
M_{\mathrm{tr}}^{B_j,B_k}(\rho).
\end{align*}

Thus, Eq.~\eqref{eq:unitary_covariance} holds for both measures.

\section{Proof of Lemma~\ref{lem:traceHS}}
\label{app:traceHS}

Since $X$ is a Hermitian operator on a $d$-dimensional Hilbert space, all its eigenvalues are real.
According to Ref.~\cite{wolkowicz1980}, we have
\begin{equation}
\lambda_{\max}(X)
\leq
m+s\sqrt{d-1},
\label{eq:WS_bound}
\end{equation}
where
\begin{equation}
m=\frac{\operatorname{Tr}(X)}{d},
\qquad
s^2=
\frac{\operatorname{Tr}(X^2)}{d}-m^2.
\label{eq:WS_ms}
\end{equation}

Since $\operatorname{Tr}(X)=0$, we have $m=0$.
Moreover, since \(X\) is Hermitian, \(X^\dagger=X\), and therefore
\begin{equation}
\operatorname{Tr}(X^2)
=
\operatorname{Tr}(X^\dagger X)
=
\|X\|_2^2.
\label{eq:Hermitian_HS}
\end{equation}
It follows from Eqs.~\eqref{eq:WS_ms} and
\eqref{eq:Hermitian_HS} that
$s^2=\|X\|_2^2/d$.
Substituting these into \eqref{eq:WS_bound},
we obtain that
\begin{equation}
\lambda_{\max}(X)
\leq
\sqrt{\frac{d-1}{d}}\,\|X\|_2.
\label{eq:lambda_max_bound}
\end{equation}


If $X$ has no positive eigenvalue, then
$\operatorname{Tr}(X)=0$ forces $X=0$,
and the inequality \eqref{eq:trace_HS} follows immediately.

If $X$ has a positive eigenvalue, then
$\lambda_{\max}(X)>0$ is its unique positive eigenvalue. Since $\operatorname{Tr}(X)=0$, the sum of
the absolute values of all negative eigenvalues is equal to
$\lambda_{\max}(X)$. Therefore,
\begin{equation}
\|X\|_1
=
2\lambda_{\max}(X).
\label{eq:trace_lambda_max}
\end{equation}
Combining \eqref{eq:lambda_max_bound} and
\eqref{eq:trace_lambda_max} proves
the inequality \eqref{eq:trace_HS}.

\section{Rank-One Projective Measurements Suffice for Optimizing $\mathcal{N}_{\gamma}^{A\to B}$}
\label{app:rankOneReduction}

We show that, for either measure, the maximization over
$\mathcal P_A$ in
Eq.~\eqref{eq:maximumTotalAveragedKDNC} can be restricted
to rank-one projective measurements. For any $j<k$, consider
an arbitrary projective measurement $\{\Pi^A_{a|jk}\}_a$ on
Alice's subsystem. For each outcome $a$, the projector
$\Pi^A_{a|jk}$ can be decomposed into mutually orthogonal
rank-one projectors as
\begin{equation}
\Pi^A_{a|jk}
=
\sum_\mu\Pi^A_{a,\mu|jk},
\qquad
\Pi^A_{a,\mu|jk}
=
\ket{u_{a,\mu|jk}}\bra{u_{a,\mu|jk}}.
\label{eq:rankOneDecomposition}
\end{equation}
Since $\{\Pi^A_{a|jk}\}_a$ is a projective measurement, the
refined projectors $\{\Pi^A_{a,\mu|jk}\}_{a,\mu}$ form a
rank-one projective measurement and satisfy
\[
\Pi^A_{a,\mu|jk}\Pi^A_{a',\mu'|jk}
=
\delta_{aa'}\delta_{\mu\mu'}
\Pi^A_{a,\mu|jk},
\qquad
\sum_{a,\mu}\Pi^A_{a,\mu|jk}=I_A.
\]

Let $p_{a,\mu|jk}$ and $\rho^B_{a,\mu|jk}$ denote the
corresponding probability and conditional state,
respectively. Using the linearity of the partial trace, we have
\begin{equation}
\begin{aligned}
\sum_\mu
p_{a,\mu|jk}\rho^B_{a,\mu|jk}
&=
\sum_\mu
\Tr_A\bigl[
(\Pi^A_{a,\mu|jk}\otimes I_B)\rho^{AB}
\bigr]
\\
&=
\Tr_A\bigl[
(\Pi^A_{a|jk}\otimes I_B)\rho^{AB}
\bigr]
\\
&=
p_{a|jk}\rho^B_{a|jk}.
\end{aligned}
\label{eq:conditionalStateDecomposition}
\end{equation}
Taking the trace of
Eq.~\eqref{eq:conditionalStateDecomposition}, we have
$p_{a|jk}=\sum_\mu p_{a,\mu|jk}$. For $p_{a|jk}>0$,
Eq.~\eqref{eq:conditionalStateDecomposition} can therefore
be written as
\begin{equation}
\rho^B_{a|jk}
=
\sum_\mu
\frac{p_{a,\mu|jk}}{p_{a|jk}}
\rho^B_{a,\mu|jk}.
\label{eq:refinedConditionalState}
\end{equation}
Thus, $\rho^B_{a|jk}$ is a convex combination of the
conditional states $\rho^B_{a,\mu|jk}$. Using the convexity
established in Lemma~\ref{lem:convexityCovariance} together
with Eq.~\eqref{eq:refinedConditionalState}, we have
\begin{equation}
p_{a|jk}
M_\gamma^{B_j,B_k}(\rho^B_{a|jk})
\leq
\sum_\mu
p_{a,\mu|jk}
M_\gamma^{B_j,B_k}(\rho^B_{a,\mu|jk}).
\label{eq:rankOneReduction}
\end{equation}

If $p_{a|jk}=0$, then $p_{a,\mu|jk}=0$ for every $\mu$,
so the inequality \eqref{eq:rankOneReduction} is also valid in this
case. Therefore, the inequality \eqref{eq:rankOneReduction} holds for
every outcome $a$. Summing \eqref{eq:rankOneReduction} over all outcomes and all pairs
$j<k$ shows that any projective measurement can be
replaced by its rank-one refinement without decreasing the
summed quantity in
Eq.~\eqref{eq:maximumTotalAveragedKDNC}. Hence, restricting the
maximization over $\mathcal P_A$ in
Eq.~\eqref{eq:maximumTotalAveragedKDNC} to rank-one projective
measurements cannot decrease the maximum. On the other hand, since
every rank-one projective measurement is itself a projective
measurement, this restriction cannot increase the maximum. Therefore,
the maximum is unchanged.

\section{Proof of Proposition~\ref{thm:localUnitaryInvariance}}
\label{app:localUnitaryInvariance}

Let $\mathcal B=\{B_i\}_{i=1}^{d+1}$ be an arbitrary complete set
of MUBs, and let $\{\Pi^A_{a|jk}\}_a$ be an arbitrary projective measurement for each $j<k$. Consider the transformed bases
$\widetilde{B}_j=V_BB_j
=\{V_B|b_m^{(j)}\rangle\}_{m=1}^{d}$
and the projectors
$\widetilde{\Pi}^A_{a|jk}
=U_A\Pi^A_{a|jk}U_A^\dagger$.
Notice that the transformed bases remain mutually unbiased since
\[
\bigl|
\langle b_m^{(j)}|V_B^\dagger V_B|b_n^{(k)}\rangle
\bigr|^2
=
\bigl|
\langle b_m^{(j)}|b_n^{(k)}\rangle
\bigr|^2
=
\frac{1}{d}
\qquad (\forall\,j\ne k).
\]

Moreover, the transformed projectors satisfy
\[
\widetilde{\Pi}^A_{a|jk}\widetilde{\Pi}^A_{a'|jk}
=
\delta_{aa'}\widetilde{\Pi}^A_{a|jk},
\qquad
\sum_a\widetilde{\Pi}^A_{a|jk}=I_A.
\]
Thus the transformed bases $\widetilde{B}_j$, $\widetilde{B}_k$ and projective measurement $\{\widetilde{\Pi}^A_{a|jk}\}_a$ are admissible choices in the maximization in
Eq.~\eqref{eq:maximumTotalAveragedKDNC}.

If Alice performs the projective measurement $\{\widetilde{\Pi}^A_{a|jk}\}_a$ on $\widetilde{\rho}^{AB}$, the probability of obtaining the measurement outcome $a$ is
\begin{equation}
\begin{aligned}
\widetilde{p}_{a|jk}
&=
\operatorname{Tr}\bigl[
(\widetilde{\Pi}^A_{a|jk}\otimes I_B)
\widetilde{\rho}^{AB}
\bigr]
\\
&=
\operatorname{Tr}\bigl[
(\Pi^A_{a|jk}\otimes I_B)\rho^{AB}
\bigr]
=
p_{a|jk}.
\end{aligned}
\label{eq:transformedProbability}
\end{equation}
The corresponding conditional state is
\begin{equation}
\begin{aligned}
\widetilde{\rho}^{B}_{a|jk}
&=
\frac{
\operatorname{Tr}_A\bigl[
(\widetilde{\Pi}^A_{a|jk}\otimes I_B)
\widetilde{\rho}^{AB}
\bigr]}
{\widetilde{p}_{a|jk}}
\\
&=
V_B
\frac{
\operatorname{Tr}_A\bigl[
(\Pi^A_{a|jk}\otimes I_B)\rho^{AB}
\bigr]}
{p_{a|jk}}
V_B^\dagger
\\
&=
V_B\rho^B_{a|jk}V_B^\dagger.
\end{aligned}
\label{eq:transformedConditionalState}
\end{equation}

By the unitary-covariance property established in
Lemma~\ref{lem:convexityCovariance}, we have
\begin{equation}
M_{\gamma}^{\widetilde{B}_j,\widetilde{B}_k}
(\widetilde{\rho}^{B}_{a|jk})
=
M_{\gamma}^{B_j,B_k}
(\rho^{B}_{a|jk}).
\label{eq:conditionalStateCovariance}
\end{equation}
Therefore,
\[
\begin{aligned}
&\sum_{j<k}\sum_a
\widetilde{p}_{a|jk}
M_{\gamma}^{\widetilde{B}_j,\widetilde{B}_k}
(\widetilde{\rho}^{B}_{a|jk})
\\
&\qquad =
\sum_{j<k}\sum_a
p_{a|jk}
M_{\gamma}^{B_j,B_k}
(\rho^{B}_{a|jk}).
\end{aligned}
\]
Thus, every choice of the bases and projective measurements
for $\rho^{AB}$ determines a choice for
$\widetilde{\rho}^{AB}$ with the same value of the
corresponding summed quantity. Hence, by the definition of
$\mathcal{N}_{\gamma}^{A\rightarrow B}$ in
Eq.~\eqref{eq:maximumTotalAveragedKDNC}, we have
$\mathcal{N}_{\gamma}^{A\rightarrow B}
(\widetilde{\rho}^{AB})
\geq
\mathcal{N}_{\gamma}^{A\rightarrow B}
(\rho^{AB})$.

Conversely,
\[
\rho^{AB}
=
(U_A^\dagger\otimes V_B^\dagger)
\widetilde{\rho}^{AB}
(U_A\otimes V_B).
\]
The same argument leads to
$\mathcal{N}_{\gamma}^{A\rightarrow B}
(\rho^{AB})
\geq
\mathcal{N}_{\gamma}^{A\rightarrow B}
(\widetilde{\rho}^{AB})$.
Therefore,
$\mathcal{N}_{\gamma}^{A\rightarrow B}
(\widetilde{\rho}^{AB})
=
\mathcal{N}_{\gamma}^{A\rightarrow B}
(\rho^{AB})$,
which proves the result.

\section{Analytical Solution of
$\mathcal{N}_{\mathrm{tr}}^{A\to B}$
for Odd-Prime Dimensional Isotropic States}
\label{app:traceIsotropic}

We calculate
$\mathcal{N}_{\mathrm{tr}}^{A\to B}(\rho_I(x))$
for the isotropic state in Eq.~\eqref{eq:isotropic} when $d$ is an odd
prime.
According to the definition in
Eq.~\eqref{eq:mtr}, for any pair $(B_j,B_k)$ and Bob's conditional states in
Eq.~\eqref{eq:conditional-isotropic},
\begin{equation}
\begin{aligned}
M_{\mathrm{tr}}^{B_j,B_k}(\rho^B_{a|jk}(x))
&\leq
\left\|
\rho^B_{a|jk}(x)-\frac{I_d}{d}
\right\|_1\\
&=
\frac{|d^2x-1|}{d^2-1}
\left\|
|u_{a|jk}^{*}\rangle\langle u_{a|jk}^{*}|-\frac{I_d}{d}
\right\|_1\\
&=
\frac{|d^2x-1|}{d^2-1}
\left[
\frac{d-1}{d}
+(d-1)\frac{1}{d}
\right]\\
&=
\frac{2|d^2x-1|}{d(d+1)}.
\end{aligned}
\label{eq:traceUpperBound}
\end{equation}
The first inequality holds because the maximally mixed state
$I_d/d$ is KD classical w.r.t. any basis pair. The second equality holds by the definition of the
trace norm. The bound in \eqref{eq:traceUpperBound}, which depends
only on $d$ and $x$, holds uniformly for all of Alice's
rank-one projective measurements and all MUB pairs
chosen by Bob.
Since $\sum_{a=1}^{d}p_{a|jk}=1$ for each basis pair
and there are $d(d+1)/2$ distinct basis pairs, \eqref{eq:maximumTotalAveragedKDNC} and
\eqref{eq:traceUpperBound} imply
\begin{equation}
\begin{aligned}
\mathcal{N}_{\mathrm{tr}}^{A\to B}(\rho_I(x))
&\leq
\max_{\mathcal{B},\mathcal{P}_A}
\sum_{j<k}\sum_{a=1}^{d}
p_{a|jk}\frac{2|d^2x-1|}{d(d+1)}
\\
&=
\frac{d(d+1)}{2}
\frac{2|d^2x-1|}{d(d+1)}
\\
&=
|d^2x-1|.
\end{aligned}
\label{eq:total-trace-upper-bound}
\end{equation}

We next show that the above upper bound is attainable.
It suffices to choose a particular complete set of MUBs and suitable projective measurements for Alice such that the bound in \eqref{eq:traceUpperBound} is attained for each pair of bases. For odd prime $d$, a suitable complete set of MUBs~\cite{kibler2018} is given by
\begin{equation}
\begin{aligned}
B_\infty&=\{|h\rangle:h\in\mathbb Z_d\},\\
B_\alpha&=\{|\alpha,n\rangle:n\in\mathbb Z_d\},
\quad
\alpha\in\mathbb Z_d,
\end{aligned}
\label{eq:standard-mub}
\end{equation}
where $|\alpha,n\rangle=
\frac{1}{\sqrt d}\sum_{h\in\mathbb Z_d}
\omega^{\alpha h^2+nh}|h\rangle$,
$\omega=e^{2\pi\mathbf{i}/d}$ with $\mathbf{i}$
denoting the imaginary unit, and
$\mathbb Z_d=\{0,1,\ldots,d-1\}$. Obviously, $B_\infty$ and
$B_0$ are the computational and Fourier bases,
respectively.

For any pair $(B_j,B_k)$ in the set $\{B_\infty,B_\alpha\}$, let $B_l$ be distinct from $B_j$ and $B_k$. Alice then performs a projective measurement $\Pi^A_{jk}=\{|u_{a|jk}\rangle\langle u_{a|jk}|\}_{a}$ on $\rho_I(x)$ such that
$|u_{a|jk}^{*}\rangle\in B_l$ for every outcome $a$. Under this strategy, we prove that the bound in \eqref{eq:traceUpperBound} is attainable.

For any $\sigma\in\mathcal{C}_{B_j,B_k}$, $\rho^B_{a|jk}(x)-\sigma$ is Hermitian and traceless. It can be written as $\rho^B_{a|jk}(x)-\sigma=Q-S$,
where $Q$ and $S$ are positive operators with support on orthogonal vector spaces. Then
$\operatorname{Tr}Q
=\operatorname{Tr}S
=\frac{1}{2}\|\rho^B_{a|jk}(x)-\sigma\|_1$.

For the unit vector $|u_{a|jk}^{*}\rangle$,
\begin{equation}
\begin{aligned}
&\bigl|\langle u_{a|jk}^{*}|
(\rho^B_{a|jk}(x)-\sigma)
|u_{a|jk}^{*}\rangle\bigr|\\
&\quad\leq
\max\bigl\{
\langle u_{a|jk}^{*}|Q|u_{a|jk}^{*}\rangle,
\langle u_{a|jk}^{*}|S|u_{a|jk}^{*}\rangle
\bigr\}\\
&\quad\leq
\max\{
\operatorname{Tr}Q,
\operatorname{Tr}S
\}\\
&\quad=
\frac{1}{2}\|\rho^B_{a|jk}(x)-\sigma\|_1 .
\end{aligned}
\label{eq:projector-bound}
\end{equation}
Therefore,
\begin{equation}
\begin{aligned}
\|\rho^B_{a|jk}(x)-\sigma\|_1
&\geq
2\bigl|\langle u_{a|jk}^{*}|
(\rho^B_{a|jk}(x)-\sigma)
|u_{a|jk}^{*}\rangle\bigr|\\
&=
2\left|
\frac{d(1-x)}{d^2-1}
+\frac{d^2x-1}{d^2-1}
-\frac{1}{d}
\right|\\
&=
\frac{2|d^2x-1|}{d(d+1)},
\end{aligned}
\label{eq:trace-lower-bound}
\end{equation}
where we used Eq.~\eqref{eq:conditional-isotropic} and a property of KD classical states, i.e.,
$\langle u_{a|jk}^{*}|\sigma|u_{a|jk}^{*}\rangle=1/d$,
which is established in Lemma~\ref{lem:overlap} below.
Applying the definition of the trace-norm measure of KD nonclassicality in Eq.~\eqref{eq:mtr}, it follows
$M_{\mathrm{tr}}^{B_j,B_k}(\rho^B_{a|jk}(x))
\geq 2|d^2x-1|/[d(d+1)]$.
Combining this lower bound with \eqref{eq:traceUpperBound},
one obtains
\begin{equation}
M_{\mathrm{tr}}^{B_j,B_k}(\rho^B_{a|jk}(x))
=
\frac{2|d^2x-1|}{d(d+1)}.
\label{eq:trace-exact-third-basis}
\end{equation}

By Eq.~\eqref{eq:trace-exact-third-basis}, the upper bound in
 \eqref{eq:traceUpperBound} is attained for every outcome $a$
 and every basis pair $(B_j,B_k)$. Hence, the upper bound in
 \eqref{eq:total-trace-upper-bound} is also attained,
 proving Eq.~\eqref{eq:trace-isotropic}.\qed

\begin{lemma}
\label{lem:overlap}
Let $B_j$, $B_k$, and $B_l$ be three distinct bases in the
complete set of MUBs in Eq.~\eqref{eq:standard-mub}. If
$\sigma\in\mathcal{C}_{B_j,B_k}$ and $|c\rangle\in B_l$, then
\begin{equation}
\langle c|\sigma|c\rangle=\frac{1}{d},
\label{eq:lemma4-overlap}
\end{equation}
where $d$ is an odd prime.
\end{lemma}

\begin{proof}
Firstly, let us consider the properties of two unitary operators. 
Define a unitary operator
$D_s=\sum_{h\in\mathbb Z_d}\omega^{sh^2}|h\rangle\langle h|$,
where $s\in\mathbb Z_d$. Then
\begin{equation}
\begin{aligned}
D_s|\alpha,n\rangle
=
\frac{1}{\sqrt d}
\sum_{h\in\mathbb Z_d}
\omega^{(\alpha+s)h^2+nh}|h\rangle
=
|\alpha+s,n\rangle.
\end{aligned}
\label{eq:Ds-action}
\end{equation}
Also, $D_s|h\rangle=\omega^{sh^2}|h\rangle$, and hence
$D_s|h\rangle\langle h|D_s^\dagger=|h\rangle\langle h|$.
It means that the rank-one projectors associated with $B_\infty$ are
invariant under $D_s$. Together with
Eq.~\eqref{eq:Ds-action}, the action of $D_s$ on these bases
can be written as
\begin{equation}
D_sB_\alpha=B_{\alpha+s},
\qquad
D_sB_\infty=B_\infty .
\label{eq:D_action}
\end{equation}

Suppose that $F$ is the discrete Fourier matrix, i.e.,
\begin{equation}
F=\frac{1}{\sqrt d}
\sum_{h,n\in\mathbb Z_d}
\omega^{nh}|h\rangle\langle n|.
\label{eq:Fourier-unitary}
\end{equation}
Then $F|n\rangle=|0,n\rangle$, $F^\dagger|0,n\rangle=|n\rangle$, and $F^\dagger|n\rangle=|0,-n\rangle$.
Hence, $F^\dagger B_\infty=B_0$ and
$F^\dagger B_0=B_\infty$.
For $\alpha\in\mathbb Z_d\setminus\{0\}$,
\begin{equation}
F^\dagger|\alpha,n\rangle
\propto
|-(4\alpha)^{-1},(2\alpha)^{-1}n\rangle.
\label{eq:F_action_vector}
\end{equation}
Note that the index $(2\alpha)^{-1}n$ runs over all elements of $\mathbb Z_d$ as $n$ varies over $\mathbb Z_d$.
 Therefore, Eq.~\eqref{eq:F_action_vector}
implies
\begin{equation}
F^\dagger B_\alpha
=
B_{-(4\alpha)^{-1}}
\qquad (\alpha\neq 0).
\label{eq:F_action}
\end{equation}


Secondly, we  show that for any given pair of bases $(B_j,B_k)$ in the
complete set of MUBs in Eq.~\eqref{eq:standard-mub}, there exists a unitary operator $U$ satisfying $(UB_j,UB_k)=(B_\infty,B_0)$.
If $B_j=B_\infty$, by Eq.~\eqref{eq:D_action}, we have
\[
D_{-k}(B_\infty,B_k)
=
(B_\infty,B_0).
\]

If $B_k=B_\infty$, we have
\[
F^\dagger D_{-j}(B_j,B_\infty)
=(B_\infty,B_0).
\]

If $(B_j,B_k)$ with $B_j\neq B_\infty$ and $B_k\neq B_\infty$,
we have
\begin{equation}
D_{(4(k-j))^{-1}}F^\dagger D_{-j}
(B_j,B_k)=(B_\infty,B_0).
\label{eq:MUB_reduction}
\end{equation}
Indeed, $D_{-j}$ first maps
$(B_j,B_k)$ to $(B_0,B_{k-j})$;
the remaining steps follow from
Eqs.~\eqref{eq:F_action} and \eqref{eq:D_action},
together with $F^\dagger B_0=B_\infty$.

Thirdly, to establish Eq.~\eqref{eq:lemma4-overlap}, we show that it suffices to show
$\langle c|\sigma|c\rangle=1/d$ for all
$\sigma\in\mathcal C_{B_\infty,B_0}$ and all $|c\rangle$
from any basis distinct from $B_\infty$ and $B_0$, where the bases are given in Eq.~\eqref{eq:standard-mub}.

Since $B_j$, $B_k$, and $B_l$ are three distinct bases in Eq.~\eqref{eq:standard-mub}, there exists a unitary operator $U$ such that $(UB_j,UB_k)=(B_\infty,B_0)$. Then $UB_l$, which is distinct from $B_\infty$ and $B_0$, also belongs to the complete set of MUBs since $D_s$ and $F^\dagger$ permute the
bases in Eq.~\eqref{eq:standard-mub}.
If $\sigma\in\mathcal C_{B_j,B_k}$ and $|c\rangle\in B_l$,
\begin{equation}
    \langle c|\sigma|c\rangle=\langle Uc|U\sigma U^\dagger|Uc\rangle.
    \label{eq:U-preserve}
\end{equation}
Note that $U|c\rangle\in UB_l$ and
$U\sigma U^\dagger\in \mathcal{C}_{UB_j,UB_k}=\mathcal{C}_{B_\infty,B_0}$, since
\[
q_{mn}^{UB_j,UB_k}(U\sigma U^\dagger)
=q_{mn}^{B_j,B_k}(\sigma)\geq 0
\]
by Eq.~\eqref{eq:kdunitary}.
Eq.~\eqref{eq:U-preserve} implies that the value
$\langle c|\sigma|c\rangle$ is preserved under the common
transformation $\sigma\mapsto U\sigma U^\dagger$ and
$|c\rangle\mapsto U|c\rangle$.
Thus, it suffices to show that $\langle c|\sigma|c\rangle=1/d$, 
where $\sigma\in\mathcal C_{B_\infty,B_0}$ and $|c\rangle$
is from any other basis distinct from $B_\infty$ and $B_0$ in Eq.~\eqref{eq:standard-mub}.

Fourthly, we prove $\langle m|\sigma|m+s\rangle=\langle0|\sigma|s\rangle$
for $m,s\in\mathbb{Z}_d$ with $s\neq0$ and $\sigma\in\mathcal C_{B_\infty,B_0}$.
By Eq.~\eqref{eq:kd}, the entries of the KD distribution w.r.t.
$(B_\infty,B_0)$ can be written as
\begin{equation}
\begin{aligned}
q_{mn}^{B_\infty,B_0}(\sigma)
&=
\langle 0,n|m\rangle
\langle m|\sigma|0,n\rangle\\
&=
\frac{1}{d}
\sum_{h\in\mathbb Z_d}
\langle m|\sigma|h\rangle
\omega^{n(h-m)}\\
&=
\frac{1}{d}
\sum_{t\in\mathbb Z_d}
\langle m|\sigma|m+t\rangle
\omega^{nt}.
\end{aligned}
\label{eq:KD_Binf_B0}
\end{equation}
Then the complex conjugate of $q_{mn}^{B_\infty,B_0}(\sigma)$ can be written as
\begin{equation}
\begin{aligned}
\bigl[
q_{mn}^{B_\infty,B_0}(\sigma)
\bigr]^*
&=
\frac{1}{d}
\sum_{t\in\mathbb Z_d}
\langle m+t|\sigma|m\rangle
\omega^{-nt}\\
&=
\frac{1}{d}
\sum_{t\in\mathbb Z_d}
\langle m-t|\sigma|m\rangle
\omega^{nt}.
\end{aligned}
\label{eq:KD_conjugate}
\end{equation}
Note that
$q_{mn}^{B_\infty,B_0}(\sigma)
=[q_{mn}^{B_\infty,B_0}(\sigma)]^*$ since $\sigma\in\mathcal C_{B_\infty,B_0}$.
It then follows that
\begin{equation}
\sum_{t\in\mathbb Z_d}
\bigl(
\langle m|\sigma|m+t\rangle
-
\langle m-t|\sigma|m\rangle
\bigr)\omega^{nt}
=
0
\qquad
(n\in\mathbb Z_d).
\label{eq:KD-reality-condition}
\end{equation}

For any $s\in\mathbb Z_d$, multiplying Eq.~\eqref{eq:KD-reality-condition}
by $\omega^{-ns}$ and summing over $n$, we obtain
\begin{equation}
\begin{aligned}
0
&=
\sum_{n\in\mathbb Z_d}\omega^{-ns}
\sum_{t\in\mathbb Z_d}
\bigl(
\langle m|\sigma|m+t\rangle
-
\langle m-t|\sigma|m\rangle
\bigr)\omega^{nt}\\
&=
\sum_{t\in\mathbb Z_d}
\bigl(
\langle m|\sigma|m+t\rangle
-
\langle m-t|\sigma|m\rangle
\bigr)
\sum_{n\in\mathbb Z_d}\omega^{n(t-s)}\\
&=
d(\langle m|\sigma|m+s\rangle
-\langle m-s|\sigma|m\rangle),
\end{aligned}
\label{eq:KD-Fourier-inversion}
\end{equation}
where we use $\sum_{n\in\mathbb Z_d}\omega^{n(t-s)}=0$ for $t \neq s$.
Eq.~\eqref{eq:KD-Fourier-inversion} implies
$\langle m|\sigma|m+s\rangle=\langle m-s|\sigma|m\rangle$
for all $m\in\mathbb Z_d$.
Replace $m$ by $m+s$ in Eq.~\eqref{eq:KD-Fourier-inversion}, then
$\langle m+s|\sigma|m+2s\rangle
=\langle m|\sigma|m+s\rangle$. Repeating this process, we obtain
\begin{equation}
\langle m+hs|\sigma|m+(h+1)s\rangle
=
\langle m|\sigma|m+s\rangle
\qquad (h\in\mathbb Z_d).
\label{eq:m+rs}
\end{equation}

If $s\neq 0$, $m+hs$ runs through all elements of
$\mathbb{Z}_d$ when $h$ runs through $\mathbb{Z}_d$, since $d$ is prime.
Take $m+hs=0$, and then
$\langle m|\sigma|m+s\rangle=\langle0|\sigma|s\rangle$
for all $m\in\mathbb{Z}_d$.

Finally, we show $\langle c|\sigma|c\rangle=\frac{1}{d}$, where $\sigma\in\mathcal C_{B_\infty,B_0}$ and $|c\rangle \in B_l$ and $B_l$ is distinct from $B_\infty$ and $B_0$.
To do this, consider a decomposition of the state $\sigma$,
\begin{equation}
\sigma=\sigma_{\mathrm{diag}}+\tau-\frac{I_d}{d},
\label{eq:sigma-decomposition}
\end{equation}
where
$\sigma_{\mathrm{diag}}
=\sum_{m\in\mathbb Z_d}\langle m|\sigma|m\rangle
|m\rangle\langle m|$
and
$\tau=I_d/d+\sigma-\sigma_{\mathrm{diag}}$.
Obviously,
$\operatorname{Tr}\sigma_{\mathrm{diag}}
=\operatorname{Tr}\tau=1$. Notice that $\langle m|\tau|m+s\rangle=\langle m|\sigma|m+s\rangle
=\langle0|\sigma|s\rangle=\langle0|\tau|s\rangle$ for $s\neq 0$.
For $s=0$, $\langle m|\tau|m\rangle=1/d=\langle0|\tau|0\rangle$. Thus $\langle m|\tau|m+s\rangle=\langle0|\tau|s\rangle$ for any $s\in \mathbb {Z}_d$.

Furthermore, $\tau$ has the spectral decomposition $\tau=\sum_{n\in\mathbb Z_d} \langle 0,n|\tau|0,n\rangle |0,n\rangle\langle 0,n|$.
For any $|0,n\rangle\in B_0$ and $|m\rangle\in B_{\infty}$,
\begin{equation}
\begin{aligned}
\langle m|\tau|0,n\rangle
&=
\frac{1}{\sqrt d}
\sum_{s\in\mathbb Z_d}
\langle m|\tau|m+s\rangle\omega^{n(m+s)}
\\
&=
\frac{1}{\sqrt d}
\sum_{s\in\mathbb Z_d}
\langle0|\tau|s\rangle\omega^{n(m+s)}
\\
&=
\left(
\sum_{s\in\mathbb Z_d}
\langle0|\tau|s\rangle\omega^{ns}
\right)
\langle m|0,n\rangle .
\end{aligned}
\label{eq:tau-Fourier-diagonal}
\end{equation}
Note that the term in parentheses of Eq.~\eqref{eq:tau-Fourier-diagonal} is independent of $m$. Thus $|0,n\rangle$ is an eigenvector of $\tau$.

By Eq.~\eqref{eq:sigma-decomposition}, we have
\[
\langle c|\sigma|c\rangle
=
\langle c|\sigma_{\mathrm{diag}}|c\rangle
+
\langle c|\tau|c\rangle
-
\frac{1}{d}.
\]
Since $B_\infty$, $B_0$ and $B_l$
are mutually unbiased, for any
$|c\rangle\in B_l$,
\[
\begin{aligned}
\langle c|\sigma_{\mathrm{diag}}|c\rangle
&=\sum_{m\in\mathbb Z_d}
\langle m|\sigma|m\rangle
|\langle c|m\rangle|^2
=\frac{\operatorname{Tr}\sigma}{d}
=\frac1d,\\[4pt]
\langle c|\tau|c\rangle
&=\sum_{n\in\mathbb Z_d}
\langle0,n|\tau|0,n\rangle
|\langle c|0,n\rangle|^2=\frac{\operatorname{Tr}\tau}{d}
=\frac1d.
\end{aligned}
\]
Therefore $\langle c|\sigma|c\rangle = \frac{1}{d}$.
\end{proof}

\bibliography{reference}

\end{document}